\documentclass[aps,prd,reprint,eqsecnum,notitlepage,nofootinbib,amsmath,amssymb,longbibliography]{revtex4-2}
\usepackage[utf8]{inputenc}
\usepackage[T1]{fontenc}
\usepackage{newtxtext,newtxmath}
\usepackage{mathtools,mathrsfs}
\usepackage{graphicx,booktabs,tabularx,longtable,array}
\makeatletter
\@ifpackagelater{array}{2024/05/31}{\let\switch@array\relax}{}
\makeatother
\usepackage[expansion=false]{microtype}
\usepackage{xcolor}
\usepackage[unicode,hypertexnames=false,colorlinks=true,linkcolor=blue!40!black,citecolor=blue!40!black,urlcolor=blue!40!black,breaklinks=true]{hyperref}
\graphicspath{{figures/setup/}{../figures/setup/}{../../figures/setup/}}
\newcolumntype{Y}{>{\raggedright\arraybackslash}X}
\newsavebox{\draftmathbox}
\newcommand{\draftmeasure}[2]{\sbox{\draftmathbox}{$\displaystyle\begin{gathered}#2\end{gathered}$}\typeout{DRAFTWIDTH:#1:\the\wd\draftmathbox}}
\newcommand{\draftfit}[2]{\sbox{\draftmathbox}{$\displaystyle\begin{gathered}#2\end{gathered}$}\ifdim\wd\draftmathbox>#1\relax
    \resizebox{#1}{!}{\usebox{\draftmathbox}}\else\usebox{\draftmathbox}\fi}
\newcommand{\ManuscriptTitle}{Gravitational entanglement: a gauge-invariant field-theoretic approach using gravitational dressing}
\hypersetup{
  pdftitle={\ManuscriptTitle},
  pdfauthor={Qidong Xu},
  pdfsubject={Gravitationally induced entanglement between two massive particles in free flight}
}

\begin{document}

\title{\ManuscriptTitle}
\author{Qidong Xu}
\email[Contact author: ]{xuqidong1994@gmail.com}
\affiliation{Long Island City, New York, 11101, USA}
\date{December 25, 2026}

\begin{abstract}
We develop a gauge-invariant field-theoretic description of gravitationally induced entanglement
between two massive particles in free flight. Within the low-energy effective field theory of
general relativity, we derive the finite-time gravitational dynamics of two massive scalar particles
prepared in spatial superpositions. Using the asymptotic boundary conditions and the associated
gravitational surface charges, we distinguish proper gauge transformations from physical asymptotic
symmetries. By incorporating the gravitational dressing of both the initial preparation and the
final measurement, we establish the invariance of the leading entanglement under proper gauge
transformations. We further show that the constraint and radiative contributions to the entangling
amplitude are separately gauge invariant. Exploiting the velocity dependence of the relativistic
constraint interaction, we identify a configuration in which the constraint contribution vanishes
while virtual graviton exchange still generates entanglement. This configuration provides a
theoretical means of isolating the contribution of quantized radiative gravitational degrees of
freedom to entanglement and distinguishing perturbative quantum gravity from models that retain the
same constraint interaction while treating the radiative sector as a classical mean field.

\end{abstract}

\maketitle

\section{\texorpdfstring{Introduction}{Introduction}}

Two massive particles, each placed in a spatial superposition, acquire branch-dependent
gravitational phases that entangle their motional states. This mechanism underlies proposals to
probe the quantum nature of gravity through gravitationally induced entanglement \cite{ref1,ref2},
reviewed in Refs. \cite{ref3,ref4}. Because the dominant interaction in the nonrelativistic regime
is the Newtonian potential, its physical interpretation has been actively debated. In a canonical
formulation of general relativity, the Newtonian potential is determined instantaneously by the
Einstein constraints rather than by independent dynamical gravitational degrees of freedom, leading
some analyses to argue that Newtonian entanglement does not directly witness quantized radiative
gravitons \cite{ref5,ref6}. Others link Newtonian entanglement to radiative quantization through
causality and complementarity~\cite{ref7,ref8}, an argument reassessed in scalar field
models~\cite{mitrakos}. The causal structure of the gravitational interaction has also been
investigated within a covariant formulation of linearized gravity~\cite{ref9}. A recurring concern
in this debate is whether gauge fixing in weak-field quantum gravity renders finite-time
entanglement predictions gauge dependent \cite{ref5}.

In this work, we approach these questions within the low-energy effective quantum field theory
(EFT) of general relativity~\cite{ref10}, in which gravity is quantized perturbatively around
Minkowski spacetime. Taking this framework as our starting point, we investigate the predictions of the
theory when both matter and gravity are treated field-theoretically.
In particular, we are interested in two closely related questions: whether gravitationally induced
entanglement between massive particles can be formulated as an explicitly gauge-invariant observable
over a finite time interval and whether one can identify a physical configuration in which the contribution
of the independent radiative gravitational degrees of freedom to entanglement is isolated from
that of the gravitational constraints.

The first question is particularly important for addressing the second. In a gauge theory such as
general relativity, the coordinate locations of particles and the metric
perturbations used to describe their interactions are generally gauge dependent. Moreover, even
for a conserved matter stress--energy tensor, the gauge variation of the linear matter--gravity
interaction integrated over a finite time interval produces boundary terms at the initial and
final times. Establishing gauge invariance therefore requires a consistent treatment of both the
gravitational dynamics and the physical preparation and readout of the matter system. A physical
interpretation of the separate contributions of the constrained and radiative gravitational fields
further requires establishing that this separation is itself preserved under the relevant gauge
transformations.

To investigate these questions, we consider two distinguishable massive particles, each described
by a single excitation of its own massive scalar field minimally coupled to gravity. Each particle
is initially prepared in an equal superposition of two freely propagating Gaussian wavepackets,
with their initial positions and momenta chosen so that the two branches of each particle
reconverge in free flight while the two particles remain spatially separated. The free-flight
configuration allows us to study gravitationally induced entanglement without introducing external
trapping potentials or recombination pulses during the interaction interval. In
particular, the matter stress--energy tensors entering the leading gravitational interaction
are conserved, which paves the way for a gauge-invariant formulation of the entanglement dynamics.

The initial gravitational state is specified on the same Cauchy slice as the matter preparation.
The Hamiltonian and momentum constraints are imposed with the matter stress–energy tensor as an
operator-valued source, so that the constrained gravitational fields are determined by the quantum
matter degrees of freedom. We prepare the radiative sector, comprising the two
transverse-traceless (TT) polarizations, in its vacuum. A mode-selective final measurement gives
operational meaning to the resulting entanglement. For related studies in trapped systems, see
Refs.~\cite{ref12,trenggana}.

Within this setting, the present work makes the following contributions:

\begin{enumerate}
\item \textit{First-principles derivation of the finite-time gravitational dynamics.} We derive the
  gravitational interaction directly from the Arnowitt--Deser--Misner (ADM) Hamiltonian
  formulation of general relativity coupled to scalar matter~\cite{ref20,ref21,ref22}. Working in
  the number-preserving one-particle sector of each species, we retain the full relativistic
  stress--energy matrix elements, finite wavepacket widths, and exact relativistic recoil.
  The finite-time matter dynamics is calculated through first order in Newton's constant $G$, including
  the instantaneous constraint interaction, virtual TT graviton exchange, and TT graviton emission
  and loss.

\item \textit{Explicit proper-gauge invariance of gravitational entanglement.} Adopting the
  presymplectic structure of general relativity and the asymptotic boundary conditions of the
  physical system, we distinguish proper gauge transformations from physical asymptotic
  symmetries~\cite{ref13,ref14,ref15,ref16}. We connect reduced phase-space quantization and Dirac
  quantization through gravitational dressing~\cite{ref17,ref18,ref19} and derive a finite-time
  Ward identity incorporating the preparation and detection endpoints. We establish that, to
  leading order, the entanglement is invariant under the admitted proper gauge transformations.
  Furthermore, the constraint and radiative TT contributions to the
  entangling amplitude are shown to be \emph{separately} proper-gauge invariant.

\item \textit{Isolation of radiative gravitational entanglement.} Exploiting the velocity dependence of
 the relativistic constraint interaction, we identify a free-flight configuration in which the leading
 constraint contribution to the entangling amplitude vanishes through a cancellation between the Newtonian
 and velocity-dependent contributions. At this stationary constraint zero,
 virtual TT graviton exchange alone generates entanglement that survives the competing effects of graviton
 emission and loss. A competing model of gravity that describes the TT sector by a classical mean field
 would predict no entanglement at this order if its constraint contribution likewise vanishes.
 Such a configuration therefore provides a theoretical means of isolating the contribution of quantized
 radiative gravitational degrees of freedom to entanglement and distinguishing between the two models of gravity.

\end{enumerate}

The paper is organized as follows. Section~II introduces the free-flight configuration, the
wavepacket modes, and the operational definition of entanglement. Section~III develops the
constrained Hamiltonian formulation of gravity, its quantization and gravitational dressing, and
establishes the proper-gauge invariance of the leading entanglement. Section~IV derives the
finite-time gravitational dynamics of the selected matter modes. Section~V evaluates the resulting
entanglement for a benchmark configuration and investigates the isolation of TT-mediated
entanglement at a stationary constraint zero. Section~VI discusses our results and their
implications. The appendices provide supporting analytical derivations and details of the
numerical evaluation.

Throughout the paper we use natural units and the Fourier conventions

\begin{equation*}
\begin{aligned}
&\begin{aligned}[t]
&\hbar=c=1,\qquad \eta_{\mu\nu}=\operatorname{diag}(-1,1,1,1),
\end{aligned}\\
&\begin{aligned}[t]
&\kappa_g^2=32\pi G,\qquad g=Gm_Am_B,
\end{aligned}\\
&\begin{aligned}[t]
&\int_{\mathbf p}=\int\frac{d^3p}{(2\pi)^3},\qquad
f(\mathbf k)=\int d^3x\,e^{i\mathbf k\cdot\mathbf x}f(\mathbf x),
\end{aligned}\\
&\begin{aligned}[t]
&f(\mathbf x)=\int_{\mathbf k}e^{-i\mathbf k\cdot\mathbf x}f(\mathbf k),
\end{aligned}
\end{aligned}
\end{equation*}

\noindent where $G$ is Newton's constant and $\kappa_g$ is the canonically normalized graviton
coupling.

\section{\texorpdfstring{Operational setup}{Operational setup}}

We consider gravitationally induced entanglement between two particles. Each
particle is a single excitation of its own massive scalar field $\phi_\alpha$ ($\alpha\in\{A,B\}$)
minimally coupled to gravity, with physical renormalized mass $m_\alpha$. The
matter stress tensors are normal ordered so that the vacuum carries zero energy. Both particles are
taken to move at nonrelativistic speeds, and we shall work in the number-preserving one-particle
sector for the finite-time dynamics calculation, omitting pair-creating and pair-annihilating terms
$a^\dagger a^\dagger$ and $aa$ since these processes are highly suppressed in the regime that we
consider.

\begin{figure*}[t]
\centering
\includegraphics[width=\textwidth]{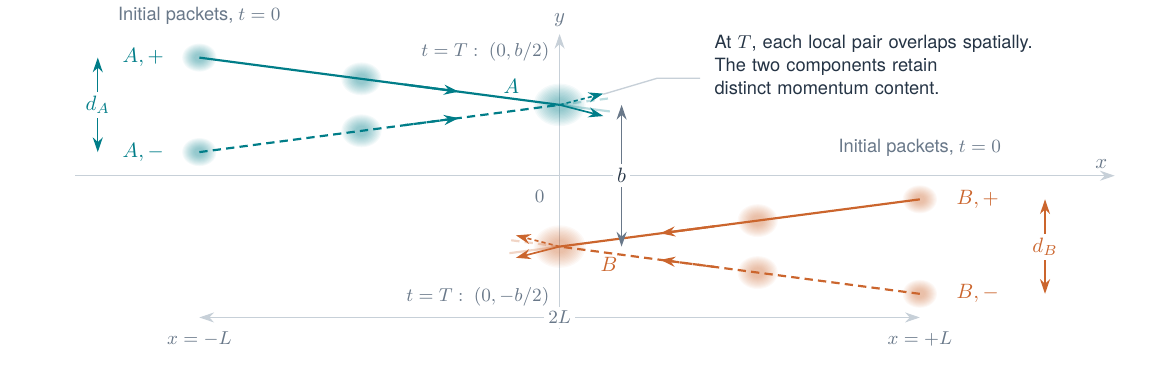}
\caption{Planar geometry of Eq.~(\ref{eq:branch-trajectories}). Particle $A$ (teal) starts at $x=-L$
and particle $B$ (orange) at $x=+L$, each in a superposition of two wavepackets (solid and dashed)
separated by $d_\alpha$. The two branches of each particle reconverge at time $T$, at $(0,b/2)$ for
$A$ and $(0,-b/2)$ for $B$, where they overlap spatially while retaining distinct transverse momenta
so that the two modes remain nearly orthogonal.}
\label{fig:setup}
\end{figure*}

The free-flight trajectories lie in the $xy$ plane ($z=0$), as illustrated in Fig.~\ref{fig:setup}. The two
particles approach each other along the $x$ axis with impact parameter $b$ along $y$, and each is
initially prepared in a superposition of two branches split along $y$ with separation distance
$d_\alpha$. In the $xy$ plane, branch $s=\pm1$ of particle $\alpha$ starts at
$\mathbf a_{\alpha,s}$ at $t=0$ and has nominal velocity $\mathbf v_{\alpha,s}$:

\begin{equation}
\label{eq:branch-trajectories}
\begin{aligned}
&\begin{aligned}[t]
\mathbf a_{A,s}&=(-L,\ b/2+s d_A/2),
\end{aligned}\\
&\begin{aligned}[t]
\mathbf v_{A,s}&=(L/T,\ -s d_A/(2T)),
\end{aligned}\\
&\begin{aligned}[t]
\mathbf a_{B,s}&=(+L,\ -b/2+s d_B/2),
\end{aligned}\\
&\begin{aligned}[t]
\mathbf v_{B,s}&=(-L/T,\ -s d_B/(2T)),
\end{aligned}\\
&\begin{aligned}[t]
\mathbf x_{\alpha,s}(t)&=\mathbf a_{\alpha,s}+\mathbf v_{\alpha,s}t.
\end{aligned}
\end{aligned}
\end{equation}

Both particles are detected at the nominal crossing time $t=T$, when the two branches of $A$
coincide at $(0,b/2)$ and the two branches of $B$ coincide at $(0,-b/2)$, so at readout the nominal
centers of $A$ and $B$ are separated by $b$. We note that there is no separate experimental
apparatus in our setup, and the free-particle energies and momenta are explicitly conserved, which
makes the later discussion of gauge invariance possible.

Each scalar field has the free mode expansion and commutation relations

\begin{equation}
\label{eq:scalar-mode-expansion}
\begin{aligned}
&\begin{aligned}[t]
\phi_\alpha(t,\mathbf x)
&=\int_{\mathbf p}\frac{1}{\sqrt{2E_{\alpha,\mathbf p}}}
\Bigl[
a_{\alpha\mathbf p}e^{-iE_{\alpha,\mathbf p}t+i\mathbf p\cdot\mathbf x}\\
&\qquad+a_{\alpha\mathbf p}^{\dagger}
e^{iE_{\alpha,\mathbf p}t-i\mathbf p\cdot\mathbf x}
\Bigr],
\end{aligned}\\
&\begin{aligned}[t]
[a_{\alpha\mathbf p},a_{\beta\mathbf q}^{\dagger}]
&=\delta_{\alpha\beta}(2\pi)^3\delta^3(\mathbf p-\mathbf q),
\end{aligned}
\end{aligned}
\end{equation}

\noindent where $E_{\alpha,\mathbf p}=\sqrt{m_\alpha^2+\mathbf p^2}$. We denote the momentum
eigenstate by $|\mathbf p\rangle_\alpha=a_{\alpha\mathbf p}^{\dagger}|0_\alpha\rangle$, normalized as
$\langle\mathbf q|\mathbf p\rangle_\alpha=(2\pi)^3\delta^3(\mathbf q-\mathbf p)$. On the
one-particle sector of species $\alpha$, the bilinear $a_{\alpha\mathbf p'}^\dagger a_{\alpha\mathbf
p}$ coincides with $|\mathbf p'\rangle_\alpha\langle\mathbf p|$, so any operator $O$ built from
$\phi_\alpha$ is determined there by its momentum-space matrix elements:

\begin{equation}
\label{eq:one-particle-restriction}
O\big|_{\text{1 particle}}
=\int_{\mathbf p,\mathbf p'}\langle\mathbf p'|O|\mathbf p\rangle_\alpha\,
|\mathbf p'\rangle_\alpha\langle\mathbf p|.
\end{equation}

Each raw branch packet is created by smearing $a^\dagger_{\alpha\mathbf p}$ with a normalized
Gaussian momentum wavefunction,

\begin{equation}
\label{eq:gaussian-branch-packets}
\begin{aligned}
&\begin{aligned}[t]
|f_{\alpha s}\rangle&=a_\alpha^\dagger[f_{\alpha s}]|0_\alpha\rangle
= \int_{\mathbf p}f_{\alpha s}(\mathbf p)
a_{\alpha\mathbf p}^\dagger |0_\alpha\rangle,
\end{aligned}\\
&\begin{aligned}[t]
f_{\alpha s}(\mathbf p)
&=(8\pi\ell_\alpha^2)^{3/4}
\exp[-\ell_\alpha^2(\mathbf p-\mathbf p_{\alpha s})^2\\
&\qquad-i\mathbf p\cdot\mathbf a_{\alpha s}],
\end{aligned}
\end{aligned}
\end{equation}

\noindent where $\mathbf p_{\alpha s}=m_\alpha\mathbf v_{\alpha s}$. The parameter $\ell_\alpha$ sets the initial
spatial localization width along each axis, and $1/(2\ell_\alpha)$ is the momentum standard
deviation. Under the dispersion $E_{\alpha,\mathbf p}$, the mean velocity is the packet average of
$\mathbf p/E_{\alpha,\mathbf p}$, which matches $\mathbf v_{\alpha,s}$ up to small relativistic
corrections. The two raw branch states of particle $\alpha$ have real overlap

\begin{equation}
\label{eq:branch-overlap}
S_\alpha=\langle f_{\alpha +}|f_{\alpha -}\rangle=
\exp\left[-\frac{d_\alpha^2}{8\ell_\alpha^2}
-\frac{\ell_\alpha^2m_\alpha^2d_\alpha^2}{2T^2}\right].
\end{equation}

Since $S_\alpha$ is nonzero, the raw packets $|f_{\alpha+}\rangle$ and $|f_{\alpha-}\rangle$ are not
orthogonal, and their field creation operators do not define independent canonical modes. To encode
a clean two-level subsystem within the one-particle Fock space of each species, we apply symmetric
orthonormalization \cite{ref23} to the span of $\{|f_{\alpha+}\rangle,|f_{\alpha-}\rangle\}$; this defines the selected orthogonal modes of particle $\alpha$:

\begin{equation}
\label{eq:orthonormal-packets}
\begin{aligned}
&\begin{aligned}[t]
w_{\alpha\pm}(\mathbf p)={}&
\frac{f_{\alpha+}(\mathbf p)+f_{\alpha-}(\mathbf p)}{2\sqrt{1+S_\alpha}}\\
&\pm\frac{f_{\alpha+}(\mathbf p)-f_{\alpha-}(\mathbf p)}{2\sqrt{1-S_\alpha}},
\end{aligned}\\
&\begin{aligned}[t]
c_{\alpha s}^\dagger={}&a_\alpha^\dagger[w_{\alpha s}],\qquad
[c_{\alpha r},c_{\beta s}^\dagger]=\delta_{\alpha\beta}\delta_{rs},
\end{aligned}
\end{aligned}
\end{equation}

\noindent which deviate minimally from the raw packets. Writing $|s\rangle_\alpha=c_{\alpha
s}^\dagger|0_\alpha\rangle$ ($s=\pm$), the two-dimensional selected subspace of each particle
carries the Pauli operators

\begin{equation}
\label{eq:mode-pauli-operators}
\begin{aligned}
&\begin{aligned}[t]
&Z=|+\rangle\langle+|-|-\rangle\langle-|,
\end{aligned}\\
&\begin{aligned}[t]
&X=|+\rangle\langle-|+|-\rangle\langle+|,
\end{aligned}\\
&\begin{aligned}[t]
&Y=-i|+\rangle\langle-|+i|-\rangle\langle+|,
\end{aligned}
\end{aligned}
\end{equation}

\noindent with $Z|s\rangle=s|s\rangle$ and $X$-eigenstates
$|\pm_x\rangle=(|+\rangle\pm|-\rangle)/\sqrt2$.

Under symmetric orthonormalization, the normalized superposition of the two raw packets,
$f_\alpha=(f_{\alpha+}+f_{\alpha-})/\sqrt{2(1+S_\alpha)}$, maps identically to $|+_x\rangle_\alpha$,
and we can now write the initial two-particle matter state as

\begin{equation}
\label{eq:initial-matter-state}
\begin{aligned}
|\mathrm{in}\rangle
&=a_A^\dagger[f_A]|0_A\rangle\otimes a_B^\dagger[f_B]|0_B\rangle\\
&=|+_x\rangle_A\otimes|+_x\rangle_B,\qquad
\rho_0=|\mathrm{in}\rangle\langle\mathrm{in}|.
\end{aligned}
\end{equation}

At the final detection time $t_f$, we adopt an operational mode-selective detector model. Under the
free scalar Hamiltonian $H_{0,\phi}=\sum_\alpha\int_{\mathbf p}E_{\alpha,\mathbf p}a_{\alpha\mathbf
p}^\dagger a_{\alpha\mathbf p}$, the selected modes evolve into the outgoing orthonormal modes

\begin{equation}
\label{eq:outgoing-modes}
\begin{aligned}
&\begin{aligned}[t]
&w_{\alpha s}^{\mathrm{out}}(\mathbf p,t_f)=e^{-iE_{\alpha,\mathbf p}t_f}
w_{\alpha s}(\mathbf p),
\end{aligned}\\
&\begin{aligned}[t]
&c_{\alpha s}^{\dagger,\mathrm{out}}(t_f)
=a_\alpha^\dagger[w_{\alpha s}^{\mathrm{out}}(t_f)].
\end{aligned}
\end{aligned}
\end{equation}

With $|w_{\alpha s}^{\mathrm{out}};1\rangle=c_{\alpha s}^{\dagger,\mathrm{out}}|0_\alpha\rangle$,
the local projector onto the two outgoing modes of species $\alpha$ and the corresponding mode
bilinears are

\begin{equation}
\label{eq:mode-projectors-and-bilinears}
\begin{aligned}
&\begin{aligned}[t]
&P_\alpha(t_f)=\sum_{s=\pm}|w_{\alpha s}^{\mathrm{out}};1\rangle
\langle w_{\alpha s}^{\mathrm{out}};1|,
\end{aligned}\\
&\begin{aligned}[t]
&P_{\mathrm{sel}}=P_A\otimes P_B,
\end{aligned}\\
&\begin{aligned}[t]
&\mathcal O^\alpha_{rs}(t_f)
=c_{\alpha r}^{\dagger,\mathrm{out}}c_{\alpha s}^{\mathrm{out}}.
\end{aligned}
\end{aligned}
\end{equation}

Gravitational recoil or graviton emission can scatter either particle outside the range of
$P_\alpha(t_f)$, reducing the probability that both particles are detected in their selected modes.

On the selected one-particle subspace, the bilinear $\mathcal O^\alpha_{rs}(t_f)$ of
Eq.~(\ref{eq:mode-projectors-and-bilinears}) acts as the matrix unit $|w_{\alpha
r}^{\mathrm{out}};1\rangle\langle w_{\alpha s}^{\mathrm{out}};1|$,
and $P_\alpha=\mathcal O^\alpha_{++}+\mathcal O^\alpha_{--}$. In the outgoing mode basis, with the
time argument suppressed, the Pauli observables of Eq.~(\ref{eq:mode-pauli-operators}) are therefore

\begin{equation*}
\begin{aligned}
&\begin{aligned}[t]
&Z_\alpha=\mathcal O^\alpha_{++}-\mathcal O^\alpha_{--},
\end{aligned}\\
&\begin{aligned}[t]
&X_\alpha=\mathcal O^\alpha_{+-}+\mathcal O^\alpha_{-+},
\end{aligned}\\
&\begin{aligned}[t]
&Y_\alpha=-i\mathcal O^\alpha_{+-}+i\mathcal O^\alpha_{-+}.
\end{aligned}
\end{aligned}
\end{equation*}

\noindent Together with $P_\alpha$, they span the operators on each selected space, so their products
span the operators on the selected two-particle space. From an operational perspective, we accept a
run when there is exactly one particle of each species and both are found in their selected modes.
The fraction of accepted runs gives the selection probability, and the local averages and joint
correlations within those runs determine every matrix element. In the one-particle sector, let
$\rho_{\mathrm{matter}}(t_f)=\operatorname{Tr}_{\mathrm{TT}}\rho_{\mathrm{tot}}(t_f)$ be the matter
state after tracing out the graviton modes. The unnormalized selected density matrix, the selection
probability, and the normalized conditional state of the detected particles are, for $\mathbf
r=(r_A,r_B)$ and $\mathbf s=(s_A,s_B)$,

\begin{equation}
\label{eq:selected-density-matrix}
\begin{aligned}
&\begin{aligned}[t]
(\widetilde\rho_{\mathrm{sel}})_{\mathbf r,\mathbf s}
&=\operatorname{Tr}\Bigl[
\rho_{\mathrm{matter}}(t_f)
\mathcal O^A_{s_A r_A}(t_f)\mathcal O^B_{s_B r_B}(t_f)\Bigr],
\end{aligned}\\
&\begin{aligned}[t]
\widetilde\rho_{\mathrm{sel}}
&=P_{\mathrm{sel}}\rho_{\mathrm{matter}}(t_f)P_{\mathrm{sel}},
\end{aligned}\\
&\begin{aligned}[t]
p_{\mathrm{sel}}&=\operatorname{Tr}\widetilde\rho_{\mathrm{sel}},
\qquad
\rho_{\mathrm{det}}=\frac{\widetilde\rho_{\mathrm{sel}}}{p_{\mathrm{sel}}}.
\end{aligned}
\end{aligned}
\end{equation}

The element with row $\mathbf r$ and column $\mathbf s$ is the expectation value of $|\mathbf
s\rangle\langle\mathbf r|$, which explains the reversed order of the indices of the bilinears.

We quantify the entanglement of the two-qubit conditional state $\rho_{\mathrm{det}}$ by its
negativity $\mathcal N(\rho)$ \cite{ref24},

\begin{equation}
\label{eq:partial-transpose-negativity}
\begin{aligned}
&\begin{aligned}[t]
&(\rho^{T_B})_{r_A r_B,s_A s_B}
=\rho_{r_A s_B,s_A r_B},
\end{aligned}\\
&\begin{aligned}[t]
&\mathcal N(\rho)=\frac{\|\rho^{T_B}\|_1-1}{2},
\end{aligned}
\end{aligned}
\end{equation}

\noindent where $T_B$ is the partial transpose on particle $B$ and
$\|M\|_1=\operatorname{Tr}\sqrt{M^\dagger M}$, so $\mathcal N(\rho_{\mathrm{det}})$ equals the sum
of the absolute values of the negative eigenvalues of $\rho_{\mathrm{det}}^{T_B}$. For two qubits,
$\mathcal N(\rho_{\mathrm{det}})>0$ is necessary and sufficient for entanglement \cite{ref25,ref26}.
Moreover, because $P_{\mathrm{sel}}=P_A\otimes P_B$ is a local filter, it maps every separable state
$\sum_j q_j\rho^A_j\otimes\rho^B_j$ with nonzero selection probability to a separable conditional
state; entanglement in $\rho_{\mathrm{det}}$ therefore certifies entanglement of
$\rho_{\mathrm{matter}}(t_f)$ prior to selection. In the following, by \emph{leading negativity} we
mean the entire term proportional to $G$ in Eq.~(\ref{eq:partial-transpose-negativity}).

\section{\texorpdfstring{Proper-gauge-invariant gravitational formulation}{Proper-gauge-invariant
gravitational formulation}}

\subsection{\texorpdfstring{ADM gravity, linearized constraints, and reduced Hamiltonian}{ADM
gravity, linearized constraints, and reduced Hamiltonian}}

Here we review general relativity coupled to the scalar fields as a constrained Hamiltonian system
and derive its linearization, gauge fixing, and the reduced order-$G$ Hamiltonian in the ADM
formalism. The constrained-Hamiltonian perspective gives a clear picture of the phase-space
structure, which provides the necessary foundation for the gauge-invariance discussion in the following
subsections.

We foliate spacetime into spacelike Cauchy slices $\Sigma_t$ of constant coordinate time $t$ and
write the metric in ADM form \cite{ref20,ref27},

\begin{equation*}
\begin{aligned}
&\begin{aligned}[t]
&ds^2=-N^2dt^2+\gamma_{ij}(dx^i+N^idt)(dx^j+N^jdt),
\end{aligned}\\
&\begin{aligned}[t]
&\partial_t=Nn+N^i\partial_i,
\end{aligned}\\
&\begin{aligned}[t]
&n=n^\mu\partial_\mu,
\end{aligned}
\end{aligned}
\end{equation*}

\noindent where $\gamma_{ij}$ is the three-dimensional spatial metric, $N$ the lapse, $N^i$ the
shift (with spatial indices lowered by $\gamma_{ij}$), and $n$ the future-directed unit normal to
$\Sigma_t$. With $D_i$ the covariant derivative compatible with $\gamma_{ij}$, the extrinsic
curvature is

\begin{equation}
\label{eq:extrinsic-curvature}
K_{ij}=-\frac1{2N}\left(\dot\gamma_{ij}-D_iN_j-D_jN_i\right),
\qquad K=\gamma^{ij}K_{ij}.
\end{equation}

We adopt the sign conventions of Refs. \cite{ref27,ref28} (see also Refs.
\cite{ref29,ref30,ref31,ref32}), in which $\varepsilon=T_{\mu\nu}n^\mu n^\nu$ and
$j_i=-\gamma_i{}^\mu n^\nu T_{\mu\nu}$ are the energy and momentum densities. Up to a total
spacetime divergence, the Einstein--Hilbert plus matter action has the bulk Lagrangian
\cite{ref20,ref27}

\begin{equation}
\label{eq:adm-lagrangian}
\begin{aligned}
L_{\mathrm{ADM}}
={}&\frac1{16\pi G}\int d^3x\,N\sqrt\gamma\\
&\quad\left({}^{(3)}R+K_{ij}K^{ij}-K^2\right)+L_m,
\end{aligned}
\end{equation}

\noindent where ${}^{(3)}R$ is the Ricci scalar of $\gamma_{ij}$ and $L_m$ is the minimally coupled
scalar matter Lagrangian.

The Legendre transformation gives the momenta $\pi^{ij}$ conjugate to $\gamma_{ij}$ and,
since neither $\dot N$ nor $\dot N^i$ appears in the Lagrangian of Eq.~(\ref{eq:adm-lagrangian}),
four primary constraints:

\begin{equation}
\label{eq:adm-canonical-momenta}
\begin{aligned}
&\pi^{ij}=\frac{\sqrt\gamma}{16\pi G}\left(K\gamma^{ij}-K^{ij}\right),
\\
&\qquad
p_N\approx0,
\\
&\qquad
p_i^N\approx0,
\end{aligned}
\end{equation}

\noindent where $\approx$ denotes weak equality on the constraint surface with Poisson brackets
evaluated before the constraints are imposed. The nonzero gravitational
Poisson brackets are $\{\gamma_{ij}(\mathbf x),\pi^{kl}(\mathbf
y)\}=\delta_{(i}^{\ k}\delta_{j)}^{\ l}\delta^3(\mathbf x-\mathbf y)$ and $\{N^a(\mathbf
x),p_b^N(\mathbf y)\}=\delta^a_b\,\delta^3(\mathbf x-\mathbf y)$ for $N^a=(N,N^i)$ and
$p_a^N=(p_N,p_i^N)$. Minimally coupled scalar matter adds the canonical pairs
$(\phi_\alpha,\Pi_\alpha)$ with no new constraints. The canonical Hamiltonian from the Legendre
transformation is

\begin{equation}
\label{eq:adm-hamiltonian}
\begin{aligned}
&\begin{aligned}[t]
H_c&=\int d^3x\,(N\mathcal H+N^i\mathcal H_i)+H_\partial,
\end{aligned}\\
&\begin{aligned}[t]
\mathcal H&=\frac{16\pi G}{\sqrt\gamma}\left(\pi_{ij}\pi^{ij}-\frac12\pi^2\right)\\
&\quad-\frac{\sqrt\gamma}{16\pi G}\,{}^{(3)}R+\sqrt\gamma\,\varepsilon,
\end{aligned}\\
&\begin{aligned}[t]
\mathcal H_i&=-2\gamma_{ij}D_k\pi^{jk}-\sqrt\gamma\,j_i,
\end{aligned}
\end{aligned}
\end{equation}

\noindent with $\pi=\gamma_{ij}\pi^{ij}$. For asymptotically flat slices with $N\to1$, $N^i\to0$,
and $\gamma_{ij}=\delta_{ij}+O(r^{-1})$, the surface term at spatial infinity is the ADM energy
\cite{ref13,ref20},

\begin{equation}
\label{eq:adm-energy}
H_\partial=E_{\mathrm{ADM}}=\frac{1}{16\pi
G}\lim_{R\to\infty}\oint_{S_R}\left(\partial_j\gamma_{ij}-\partial_i\gamma_{jj}\right)dS_i.
\end{equation}

In the current canonical formulation, the momentum relations (primary constraints) in
Eq.~(\ref{eq:adm-canonical-momenta}) leave the velocities of the lapse and shift undetermined. To
retain the degrees of freedom in those velocities in Hamilton's equations explicitly, the total
Hamiltonian appends the four primary constraints with arbitrary multipliers $u^a$,
$H_T=H_c+\int d^3x\,u^ap_a^N$. Requiring that the primary constraints be preserved in time,
$\dot p_N=\{p_N,H_T\}=-\mathcal H\approx0$ and $\dot p_i^N=-\mathcal H_i\approx0$, produces four
secondary constraints, namely the Hamiltonian and momentum constraints \cite{ref21,ref22}:

\begin{equation}
\label{eq:einstein-constraints}
\begin{aligned}
&\begin{aligned}[t]
&{}^{(3)}R+K^2-K_{ij}K^{ij}=16\pi G\,\varepsilon,
\end{aligned}\\
&\begin{aligned}[t]
&D_j\left(K^{ij}-\gamma^{ij}K\right)=8\pi G\,j^i.
\end{aligned}
\end{aligned}
\end{equation}

All eight constraints $(p_a^N,\mathcal H_a)$ are first class (their Poisson brackets close weakly on
the constraint surface), and their preservation generates no further bulk constraints
\cite{ref21,ref22,ref33}. As reviewed in Appendix~\ref{app:symplectic}, a Hamiltonian generator
$\mathcal G$ acts on any phase-space function $F$ through the Poisson bracket, $\delta
F=\{F,\mathcal G\}$. In general relativity, an infinitesimal spacetime deformation with four
parameters $\epsilon^a(t,\mathbf x)=(\epsilon^0,\epsilon^i)$ corresponds to the spacetime vector
field $\delta x=\epsilon^0 n+\epsilon^i\partial_i$, generating normal slice deformations
($\epsilon^0$) and spatial diffeomorphisms within the slice ($\epsilon^i$). The corresponding bulk
generator is a linear combination of the eight first-class constraints \cite{ref33,ref34},

\begin{equation}
\label{eq:gauge-generator}
\mathcal G[\epsilon]=\int d^3x\left[\epsilon^a\mathcal H_a+(\dot\epsilon^a+B^a)\,p_a^N\right],
\end{equation}

\noindent with $B^0=\epsilon^i\partial_iN-N^i\partial_i\epsilon^0$ and
$B^i=\epsilon^j\partial_jN^i-N^j\partial_j\epsilon^i+\gamma^{ij}(\epsilon^0\partial_jN-N\partial_j\epsilon^0)$.

We now pass from the extended phase space to the standard ADM phase space
$(\gamma_{ij},\pi^{ij};\phi_\alpha,\Pi_\alpha)$ by imposing $p_a^N=0$ and $\dot N^a=u^a$ for the
primary pairs $(N^a,p_a^N)$, where the $u^a$ were introduced as Lagrange multipliers. This yields
the ADM action \cite{ref20}

\begin{equation}
\label{eq:adm-action}
\begin{aligned}
S_{\mathrm{ADM}}&=\int dt\Bigl\{
\int d^3x\bigl[\pi^{ij}\dot\gamma_{ij}\\
&\quad+\sum_\alpha\Pi_\alpha\dot\phi_\alpha
-N^a\mathcal H_a\bigr]-H_\partial\Bigr\},
\end{aligned}
\end{equation}

\noindent governed by the Hamiltonian $H_{\mathrm{ADM}}\equiv H_c$ of Eq.~(\ref{eq:adm-hamiltonian})
with four first-class constraints $\mathcal H_a\approx0$, where $N$ and $N^i$ now serve as Lagrange
multipliers whose values are fixed by preserving a choice of gauge in time.

To linearize gravity around Minkowski spacetime, we introduce the perturbation variables

\begin{equation}
\label{eq:linearized-adm-variables}
\begin{aligned}
&\begin{aligned}[t]
&\gamma_{ij}=\delta_{ij}+\kappa_gh_{ij},
\end{aligned}\\
&\begin{aligned}[t]
&N=1+N^{(1)},
\end{aligned}\\
&\begin{aligned}[t]
&p^{ij}=\kappa_g\pi^{ij},
\end{aligned}
\end{aligned}
\end{equation}

\noindent where the lapse perturbation $N^{(1)}$ and the shift $N^i$ are first order in the
metric perturbation. The rescaling of the gravitational
canonical pair preserves its Poisson bracket, $\{h_{ij}(\mathbf x),p^{kl}(\mathbf
y)\}=\delta_{(i}^{\ k}\delta_{j)}^{\ l}\delta^3(\mathbf x-\mathbf y)$. To linear order, we also have
${}^{(3)}R=\kappa_g(\partial_i\partial_jh_{ij}-\nabla^2h_{ii})$, $K_{ij}=-\tfrac{\kappa_g}2\dot
h_{ij}+\tfrac12(\partial_iN_j+\partial_jN_i)$ [Eq.~(\ref{eq:extrinsic-curvature})], and
$p_{ii}=4K/\kappa_g$. To capture the leading order-$G$ dynamics, we retain the quadratic
pure-gravity Hamiltonian and the linear coupling to the flat-background matter sources
$\varepsilon=T^{00}$, $j_i=T^{0i}$, and $\mathsf T^{ij}=T^{ij}$ (with spatial trace
$S=\delta_{ij}\mathsf T^{ij}$), which obey zeroth-order conservation
$\dot\varepsilon+\partial_ij_i=0$ and $\dot j_i+\partial_j\mathsf T^{ij}=0$.

Furthermore, the physical and gauge degrees of freedom are separated from each other via the
transverse and TT projectors

\begin{equation}
\label{eq:tt-projector}
\begin{aligned}
&\begin{aligned}[t]
&P^\perp_{ij}=\delta_{ij}-\frac{k_ik_j}{k^2},
\end{aligned}\\
&\begin{aligned}[t]
&\Pi^{\mathrm{TT}}_{ij,kl}=\frac12\left(P^\perp_{ik}P^\perp_{jl}+P^\perp_{il}P^\perp_{jk}-P^\perp_{ij}P^\perp_{kl}\right),
\end{aligned}
\end{aligned}
\end{equation}

\noindent which isolate the two TT canonical pairs
$h^{\mathrm{TT}}_{ij}=\Pi_{ij,kl}^{\mathrm{TT}}h_{kl}$ and
$p^{\mathrm{TT}}_{ij}=\Pi^{\mathrm{TT}}_{ij,kl}p_{kl}$. The remaining four gravitational degrees of
freedom form four canonical pairs,

\begin{equation}
\label{eq:gauge-canonical-pairs}
\begin{aligned}
&\begin{aligned}[t]
Q_0&=\frac12\nabla^{-2}p_{ii},
&P_0&=\partial_i\partial_jh_{ij}-\nabla^2h_{ii},
\end{aligned}\\
&\begin{aligned}[t]
Q_i&=(M^{-1})_{ij}F_j,
&P_i&=-2\partial_jp_{ij},
\end{aligned}
\end{aligned}
\end{equation}

\noindent where $F_i=\partial_jh_{ij}-\tfrac13\partial_ih_{jj}$ and
$M_{ij}=\nabla^2\delta_{ij}+\tfrac13\partial_i\partial_j$. These pairs satisfy $\{Q_a(\mathbf
x),P_b(\mathbf y)\}=\delta_{ab}\delta^3(\mathbf x-\mathbf y)$, commute with
$(h^{\mathrm{TT}}_{ij},p^{\mathrm{TT}}_{kl})$, and cast the linearized constraints of
Eq.~(\ref{eq:einstein-constraints}) into the simple form

\begin{equation}
\label{eq:linearized-constraints}
C_0=P_0-\frac{\kappa_g}2\varepsilon=0,
\qquad
C_i=P_i-\kappa_gj_i=0,
\end{equation}

\noindent or $P_a=\kappa_g J_a$ with $J_0=\varepsilon/2$ and $J_i=j_i$. Directly from
Eq.~(\ref{eq:gauge-canonical-pairs}), the six components of the spatial perturbation decompose as

\begin{equation}
\label{eq:metric-decomposition}
h_{ij}=h_{ij}^{\mathrm{TT}}-\frac12\delta_{ij}\nabla^{-2}P_0+\partial_iQ_j+\partial_jQ_i.
\end{equation}

We now fix the gauge by imposing the \textbf{reference section} $Q_a=0$ and requiring that it be
preserved in time. Because $K=\tfrac{\kappa_g}2\nabla^2Q_0$, the condition $Q_0=0$ is maximal
slicing ($K=0$) \cite{ref35}. Substituting $Q_i=0$ and Eq.~(\ref{eq:linearized-constraints}) into
Eq.~(\ref{eq:metric-decomposition}) gives the spatial metric

\begin{equation}
\label{eq:reference-spatial-metric}
\begin{aligned}
&\begin{aligned}[t]
&\gamma_{ij}=(1+2\psi)\delta_{ij}+\kappa_gh_{ij}^{\mathrm{TT}},
\end{aligned}\\
&\begin{aligned}[t]
&\psi=-\frac{\kappa_g}4\nabla^{-2}P_0,
\end{aligned}\\
&\begin{aligned}[t]
&\nabla^2\psi=-4\pi G\varepsilon,
\end{aligned}
\end{aligned}
\end{equation}

\noindent whose scalar part is conformal to $\delta_{ij}$ while the independent TT part is still
present. Here $\psi$ is minus the Newtonian potential ($\psi>0$ for a positive mass).

The scalar constraint has now fixed the scalar part of the spatial metric. To see which momentum
data remain independent, we apply Eq.~(\ref{eq:adm-canonical-momenta}) on the maximal slice to obtain
$p_{ij}=-2K_{ij}/\kappa_g$. The York decomposition \cite{ref32,ref36} gives $K_{ij}=(\mathbb
LW)_{ij}+K_{ij}^{\mathrm{TT}}$ with $(\mathbb
LW)_{ij}=\partial_iW_j+\partial_jW_i-\tfrac23\delta_{ij}\partial_lW_l$. The momentum constraint
determines $W_i$ from $M_{ij}W_j=8\pi G\,j_i$, while
$K_{ij}^{\mathrm{TT}}=-\tfrac{\kappa_g}2p_{ij}^{\mathrm{TT}}$. The independent gravitational data
are consequently the TT pair $(h_{ij}^{\mathrm{TT}},p_{ij}^{\mathrm{TT}})$.

Preserving this gauge under the ADM evolution of Eq.~(\ref{eq:adm-action}), $\dot
Q_a=\{Q_a,H_{\mathrm{ADM}}\}=0$, fixes the lapse and shift:

\begin{equation*}
\nabla^2N^{(1)}=4\pi G(\varepsilon+S),
\qquad
M_{ij}N_j=16\pi G\,j_i,
\end{equation*}

\noindent with $\partial_iN_i=3\dot\psi$ ensuring $K=-3\dot\psi+\partial_iN_i=0$ throughout the
evolution. In Fourier space, the expressions for the constrained fields and multipliers are

\begin{equation}
\label{eq:constraint-and-multiplier-solutions}
\begin{aligned}
&\begin{aligned}[t]
\psi(\mathbf k)&=\frac{4\pi G}{k^2}\varepsilon(\mathbf k),
\end{aligned}\\
&\begin{aligned}[t]
W_i(\mathbf k)&=-\frac{8\pi G}{k^2}\left(\delta_{ij}-\frac{k_ik_j}{4k^2}\right)j_j(\mathbf k),
\end{aligned}\\
&\begin{aligned}[t]
N^{(1)}(\mathbf k)&=-\frac{4\pi G}{k^2}\left[\varepsilon(\mathbf k)+S(\mathbf k)\right],
\end{aligned}\\
&\begin{aligned}[t]
N_i^T(\mathbf k)&=-\frac{16\pi G}{k^2}j_i^T(\mathbf k),
\end{aligned}\\
&\begin{aligned}[t]
N_i^L(\mathbf k)&=-\frac{12\pi G}{k^2}j_i^L(\mathbf k),
\end{aligned}
\end{aligned}
\end{equation}

\noindent where $j_i^T=P^\perp_{ij}j_j$ and $j_i^L=(\delta_{ij}-P^\perp_{ij})j_j$ are the transverse
and longitudinal currents (and similarly for $N_i$), and we see that each field in
Eq.~(\ref{eq:constraint-and-multiplier-solutions}) is determined instantaneously by the matter
sources.

To verify the symplectic structure of the surviving degrees of freedom, we rewrite the gravitational
canonical one-form $\Theta_g=\int d^3x\,p^{ij}dh_{ij}$ and symplectic form $\omega_g=d\Theta_g$
(Appendix~\ref{app:symplectic} reviews the conventions and the symplectic reduction) using
Eq.~(\ref{eq:metric-decomposition}), obtaining

\begin{equation}
\label{eq:gravitational-symplectic-form}
\begin{aligned}
&\begin{aligned}[t]
\Theta_g&=\int d^3x\left(p_{\mathrm{TT}}^{ij}\,dh_{ij}^{\mathrm{TT}}+P_a\,dQ_a\right)\\
&\quad-d\!\int d^3x\,P_0Q_0,
\end{aligned}\\
&\begin{aligned}[t]
\omega_g&=d\Theta_g\\
&=\int d^3x\left(dp_{\mathrm{TT}}^{ij}\wedge dh_{ij}^{\mathrm{TT}}+dP_a\wedge dQ_a\right).
\end{aligned}
\end{aligned}
\end{equation}

On the reference section $Q_a=0$, all tangent variations obey $dQ_a=0$, so both the gauge pairs
$P_a\,dQ_a$ and the exact differential $-d\int P_0Q_0$ drop out. The remaining matter and TT
variables therefore retain their canonical brackets, agreeing with the Dirac brackets of the
second-class set $(Q_a,C_a)$ \cite{ref38}.

Since we have been working only with canonical variables, restricting the ADM Hamiltonian of
Eq.~(\ref{eq:adm-hamiltonian}) to the constrained reference section gives the Hamiltonian of the
surviving matter and TT variables (see the derivations in Appendix~\ref{app:reduced-adm}):

\begin{equation}
\label{eq:reduced-hamiltonian}
\begin{aligned}
&\begin{aligned}[t]
H_{\mathrm{red}}&=H_m^{(0)}+H_{\mathrm{TT}}^{(0)}+H_{\mathrm{TT}}+H_C,
\end{aligned}\\
&\begin{aligned}[t]
H_{\mathrm{TT}}^{(0)}&=\frac12\int d^3x\left[p_{ij}^{\mathrm{TT}}p_{ij}^{\mathrm{TT}}
+(\partial_kh_{ij}^{\mathrm{TT}})^2\right],
\end{aligned}\\
&\begin{aligned}[t]
H_{\mathrm{TT}}&=-\frac{\kappa_g}{2}\int d^3x\,h_{ij}^{\mathrm{TT}}\mathsf T^{ij},
\end{aligned}\\
&\begin{aligned}[t]
H_C&=\int d^3x\left[
\frac{(\mathbb LW)_{ij}(\mathbb LW)_{ij}}{16\pi G}
-\frac{(\nabla\psi)^2}{8\pi G}-\psi S\right],
\end{aligned}
\end{aligned}
\end{equation}

\noindent where $H_m^{(0)}$ is the free matter Hamiltonian, $H_{\mathrm{TT}}^{(0)}$ and
$H_{\mathrm{TT}}$ are the free TT Hamiltonian and its coupling to matter, and $H_C$ is the
instantaneous constraint interaction. Substituting the scalar and longitudinal solutions of
Eq.~(\ref{eq:constraint-and-multiplier-solutions}) into $H_C$, we obtain

\begin{equation}
\label{eq:constraint-interaction}
\begin{aligned}
&\begin{aligned}[t]
&H_C=-\frac{\kappa_g^2}{8}\int_{\mathbf k}\mathcal C[T,T](\mathbf k),
\end{aligned}\\
&\begin{aligned}[t]
&H_C^{AB}=-\frac{\kappa_g^2}{4}\int_{\mathbf k}\mathcal C[T_A,T_B](\mathbf k),
\end{aligned}
\end{aligned}
\end{equation}

\noindent where we define the bilinear Fourier kernel for any two stress--energy sources $T^{(1)}$
(evaluated at $+\mathbf k$) and $T^{(2)}$ (evaluated at $-\mathbf k$) by

\begin{equation}
\label{eq:constraint-kernel}
\begin{aligned}
&\mathcal C\big[T^{(1)},T^{(2)}\big](\mathbf k)\\
&\quad=\frac1{k^2}\biggl[\frac12\varepsilon^{(1)}\varepsilon^{(2)}
-2\mathbf j_{T}^{(1)}\cdot\mathbf j_{T}^{(2)}
-\frac32\mathbf j_{L}^{(1)}\cdot\mathbf j_{L}^{(2)}\\
&\qquad\quad+\frac12\left(\varepsilon^{(1)}S^{(2)}
+S^{(1)}\varepsilon^{(2)}\right)\biggr],
\end{aligned}
\end{equation}

\noindent with $S^{(\alpha)}=\operatorname{tr}\mathsf T^{(\alpha)}$. The kernel is derived for the
total source $T=T_A+T_B$, for which $\mathcal C[T,T]=\mathcal C[T_A,T_A]+\mathcal
C[T_B,T_B]+\mathcal C[T_A,T_B]+\mathcal C[T_B,T_A]$; since $\mathcal C[T_B,T_A](\mathbf k)=\mathcal
C[T_A,T_B](-\mathbf k)$, the two mutual terms have equal integrals and double the prefactor in
$H_C^{AB}$. Each piece of Eq.~(\ref{eq:constraint-kernel}) is an instantaneous spatial interaction:
the $\varepsilon^{(1)}\varepsilon^{(2)}$ term gives Newtonian attraction, the current terms encode
gravitomagnetic coupling, and the $\varepsilon S$ terms incorporate kinetic-stress and pressure
contributions to the active gravitational mass. For slow particles, using $\int_{\mathbf
k}e^{i\mathbf k\cdot\mathbf r}/k^2=1/(4\pi r)$, we recover the familiar Newtonian potential energy,

\begin{equation}
\label{eq:newtonian-limit}
\begin{aligned}
H_C^{AB}&\longrightarrow
-\frac{\kappa_g^2}{8}\int_{\mathbf k}\frac{\varepsilon_A(\mathbf k)\varepsilon_B(-\mathbf k)}{k^2}\\
&=-G\int d^3x\,d^3y\,
\frac{\varepsilon_A(\mathbf x)\varepsilon_B(\mathbf y)}{|\mathbf x-\mathbf y|}\\
&\longrightarrow-\frac{Gm_Am_B}{r}
\end{aligned}
\end{equation}

\noindent for sharply localized sources separated by $r$. More generally, for classical point
particles with arbitrary velocities, Eqs.~(\ref{eq:constraint-interaction}) and
(\ref{eq:constraint-kernel}) reproduce the instantaneous two-body interaction in Eq.~(1)
of Ref.~\cite{ledvinka}.

\subsection{\texorpdfstring{Boundary prescription and proper gauge}{Boundary prescription and proper
gauge}}

In the ADM formulation, both a local change of slicing and an asymptotic time translation are
generated in the bulk by the Hamiltonian constraint. Yet the former is a gauge redundancy, while the
latter describes physical time evolution. To distinguish them, we must examine the surface term in
the Hamiltonian generator, which requires us to first specify the boundary conditions at spatial
infinity. Physically, an isolated gravitating system of finite energy and momentum produces a
Coulombic $1/r$ spatial metric tail and a $1/r^2$ extrinsic curvature, while localized matter and
finite-energy gravitational radiation fall off accordingly. To ensure that both the canonical
symplectic form and all asymptotic Poincar\'{e} charges remain finite, we adopt the
Regge--Teitelboim asymptotic falloff and parity conditions at spatial infinity \cite{ref13,ref39}:
with $\mathbf n=\mathbf x/r$,

\begin{equation}
\label{eq:asymptotic-falloffs-and-parity}
\begin{aligned}
&\begin{aligned}[t]
&\gamma_{ij}=\delta_{ij}+\frac{\bar h_{ij}(\mathbf n)}{r}+O(r^{-2}),
\end{aligned}\\
&\begin{aligned}[t]
&\pi^{ij}=\frac{\bar\pi^{ij}(\mathbf n)}{r^2}+O(r^{-3}),
\end{aligned}\\
&\begin{aligned}[t]
&\bar h_{ij}(-\mathbf n)=\bar h_{ij}(\mathbf n),
\qquad
\bar\pi^{ij}(-\mathbf n)=-\bar\pi^{ij}(\mathbf n),
\end{aligned}
\end{aligned}
\end{equation}

\noindent together with corresponding derivative falloffs, rapidly decaying matter fields, and
smooth interior data.

Let $\mathcal M$ be the ADM phase space of smooth Cauchy data
$z=(\gamma_{ij},\pi^{ij};\phi_\alpha,\Pi_\alpha)$ on $\Sigma$ satisfying these boundary conditions.
Imposing the Hamiltonian and momentum constraints gives the constrained phase space

\begin{equation}
\label{eq:constraint-surface}
\Gamma=\left\{z\;\middle|\;
\begin{array}{l}
\gamma_{ij}\text{ is positive definite},\\
\mathcal H[z]=0,\quad\mathcal H_i[z]=0,\\
z\text{ is smooth in the interior}\\
\text{and obeys the asymptotic}\\
\text{falloff conditions}
\end{array}\right\}.
\end{equation}

Let $z(s)$ be a smooth curve on the constraint surface of Eq.~(\ref{eq:constraint-surface}) with
$z(0)=z$. Its tangent vector at $z$ is $v=\left.\frac{d}{ds}\right|_{s=0}z(s)\in T_z\Gamma$, which
obeys the linearized constraints $(d\mathcal H_a)_z(v)=0$ and the linearized boundary conditions of
Eq.~(\ref{eq:asymptotic-falloffs-and-parity}). Such a curve may describe a change in the physical
preparation, e.g., varying the relative velocity of the incoming particles, a physical symmetry
transformation, e.g., an asymptotic Lorentz boost of the entire system, or a gauge transformation,
such as a local change of slicing at fixed asymptotic time. We are interested in distinguishing the
latter two possibilities among transformations induced by spacetime diffeomorphisms.

Among canonical transformations induced by spacetime diffeomorphisms, we call a transformation
allowed if it maps $\Gamma$ onto itself. To identify the transformations induced by spacetime
diffeomorphisms, consider a smooth one-parameter family of spacetime diffeomorphisms $\varphi_s$
with $\varphi_0=\mathrm{id}$ and $\left.\frac{d}{ds}\right|_{s=0}\varphi_s(x)
=\kappa_g\xi^\mu(x)\left.\partial_\mu\right|_x$. Under the pullback action of $\varphi_s$, the
infinitesimal transformation of the metric is $\delta_\xi
g=\left.\frac{d}{ds}\right|_{s=0}\varphi_s^*g =\mathcal L_{\kappa_g\xi}g$, and similarly for the
scalar fields. Writing $g_{\mu\nu}=\eta_{\mu\nu}+\kappa_g h_{\mu\nu}$ with $\eta_{\mu\nu}$ fixed and
$\xi_\mu=\eta_{\mu\nu}\xi^\nu$ gives

\begin{equation}
\label{eq:diffeomorphism-variations}
\begin{aligned}
&\begin{aligned}[t]
&\delta_\xi h_{\mu\nu}=\partial_\mu\xi_\nu+\partial_\nu\xi_\mu+\kappa_g(\mathcal L_\xi h)_{\mu\nu},
\end{aligned}\\
&\begin{aligned}[t]
&\delta_\xi\phi_\alpha=\kappa_g\xi^\mu\partial_\mu\phi_\alpha.
\end{aligned}
\end{aligned}
\end{equation}

At linear order the spatial metric perturbation changes by a symmetrized gradient, leaving its TT
part unchanged for decaying $\xi^\mu$ \cite{ref37}. To see how
Eq.~(\ref{eq:diffeomorphism-variations}) acts on the Cauchy data, we decompose the spacetime vector
field into its normal and tangential parts on $\Sigma$,

\begin{equation*}
\kappa_g\xi^\mu\partial_\mu = \kappa_g\big[\xi^0(N n + N^i\partial_i) + \xi^i\partial_i\big] =
\epsilon^0 n + \epsilon^i\partial_i,
\end{equation*}

\noindent where $\epsilon^0=\kappa_g N\xi^0$ and $\epsilon^i=\kappa_g(\xi^i+N^i\xi^0)$. With these
deformation parameters, the bulk generator in Eq.~(\ref{eq:gauge-generator}) reproduces the local
field transformations of Eq.~(\ref{eq:diffeomorphism-variations}) on solution
histories~\cite{ref33}. The first-class constraint algebra ensures that the induced transformations
preserve the bulk constraints. To be allowed, however, they must also preserve the asymptotic
falloff and parity conditions of Eq.~(\ref{eq:asymptotic-falloffs-and-parity}). For example,
Eq.~(\ref{eq:asymptotic-falloffs-and-parity}) allows for asymptotic Poincar\'{e} transformations,
decaying deformations, and certain angle-dependent deformations of odd parity \cite{ref13,ref39},
but a spatial dilation changes the leading metric and is excluded.

To distinguish gauge redundancies from physical symmetries, we examine the action of allowed
diffeomorphisms on the constrained phase space $\Gamma$. Let $\Omega_\Gamma=\iota^*\Omega_\Sigma$ be
the pullback of the canonical symplectic form along the inclusion
$\iota:\Gamma\hookrightarrow\mathcal M$. The kernel of this presymplectic form,
$\ker(\Omega_\Gamma)_z=\{u\in T_z\Gamma\mid\Omega_{\Gamma,z}(v,u)=0\quad\forall\,v\in T_z\Gamma\}$,
has a direct physical interpretation. On $\Gamma$, Hamilton's equations take the form
$\Omega_{\Gamma,z}(v,\dot z)=d(H_{\mathrm{ADM}}|_\Gamma)_z(v)$ for every $v\in T_z\Gamma$. Any
vector in $\ker(\Omega_\Gamma)_z$ can therefore be added to $\dot z$ without altering these
equations. This indeterminacy reflects the gauge freedom to describe the same spacetime using
different slicings and spatial coordinates in the interior while keeping the asymptotic clock and
frame fixed.

To determine whether the Hamiltonian vector field associated with an allowed deformation
$\epsilon^a=(\epsilon^0,\epsilon^i)$ lies in this kernel, we must first ensure that its generator is
functionally differentiable on $\mathcal M$. Upon eliminating the primary constraint pairs, the bulk
generator in Eq.~(\ref{eq:gauge-generator}) reduces to the smeared constraints $\int_\Sigma
d^3x\,\epsilon^a\mathcal H_a$. Since the constraints contain spatial derivatives, varying this
integral at fixed $\epsilon^a$ and integrating by parts can produce a surface term at spatial
infinity. To ensure functional differentiability, we supplement the bulk generator with a surface
charge $\mathcal Q_\partial[\epsilon]$ whose variation cancels this term~\cite{ref13,ref16} (see
Appendix~\ref{app:symplectic}~3 for the case of spatial diffeomorphisms),

\begin{equation}
\label{eq:boundary-improved-generator}
\mathscr G_\Sigma[\epsilon]=\int_\Sigma d^3x\,\epsilon^a\mathcal H_a+\mathcal Q_\partial[\epsilon].
\end{equation}

For $v,w\in T_z\mathcal M$, the canonical symplectic form is

\begin{equation*}
\begin{aligned}
\Omega_{\Sigma,z}(v,w)={}&\int_\Sigma d^3x\,\Bigl[
v_\pi^{ij}w_{\gamma\,ij}-w_\pi^{ij}v_{\gamma\,ij}\\
&+\sum_\alpha\big(v_{\Pi_\alpha}w_{\phi_\alpha}-w_{\Pi_\alpha}v_{\phi_\alpha}\big)
\Bigr].
\end{aligned}
\end{equation*}

For an allowed deformation, the Hamiltonian vector field $X_\epsilon\equiv X_{\mathscr
G_\Sigma[\epsilon]}$ associated with Eq.~(\ref{eq:boundary-improved-generator}) is tangent to
$\Gamma$. Taking the differential of Eq.~(\ref{eq:boundary-improved-generator}) at fixed
$\epsilon^a$, we obtain for any $v\in T_z\Gamma$,

\begin{equation}
\label{eq:presymplectic-charge-criterion}
\begin{aligned}
\Omega_{\Gamma,z}(v,X_\epsilon(z))
&=(d_\Gamma\mathscr G_\Sigma[\epsilon])_z(v)\\
&=(d_\Gamma\mathcal Q_\partial[\epsilon])_z(v),
\end{aligned}
\end{equation}
where $d_\Gamma F\equiv d(F|_\Gamma)$.

Equation~(\ref{eq:presymplectic-charge-criterion}) allows us to distinguish two classes of
transformations \cite{ref13,ref14,ref15,ref16,ref38}.

\begin{itemize}
\item \textbf{Proper gauge transformations} are generated by vector fields satisfying
  $X_\epsilon(z)\in\ker(\Omega_\Gamma)_z$ for every $z\in\Gamma$. Equivalently, $d_\Gamma\mathcal
  Q_\partial[\epsilon]\equiv0$. The charge is constant on each connected component, and we normalize
  it to zero.
\item \textbf{Asymptotic symmetries} act nontrivially on the physical phase space. Their generators
  satisfy $d_\Gamma\mathcal Q_\partial[\epsilon]\not\equiv0$, so the charge varies with the physical
  data.\footnote{More generally, in asymptotically flat spacetimes with radiative null infinity, nonvanishing surface
charges associated with Bondi--Metzner--Sachs (BMS) supertranslations \cite{ref40,ref41,ref42}
encode physically observable effects such as gravitational-wave displacement memory \cite{ref43}.
Quotienting by the normal subgroup $G_{\mathrm{proper}}$ of proper gauge transformations defines the
physical phase space $\Gamma_{\mathrm{phys}}=\Gamma/G_{\mathrm{proper}}$ and the asymptotic symmetry
group $G_{\mathrm{asym}}=G_{\mathrm{allowed}}/G_{\mathrm{proper}}$; under the Regge--Teitelboim
conditions of Eq.~(\ref{eq:asymptotic-falloffs-and-parity}), $G_{\mathrm{asym}}$ is the Poincar\'{e}
group \cite{ref13,ref39}.
}
\end{itemize}

In our gauge-invariance proof below, we work with smooth proper gauge parameters $\xi^\mu(t,\mathbf
x)=O(r^{-1})$ uniformly over the finite flight interval. Each spatial derivative improves the
falloff by one power of $r$, and time derivatives preserve it. We note that the decaying Green
operators of Eq.~(\ref{eq:gauge-canonical-pairs}) already enforce this boundary distinction
implicitly in the reduction. For these spatial parameters, $\delta_\xi F_i=M_{ij}\xi_j$ gives
$\delta_\xi Q_i=(M^{-1}M)_{ij}\xi_j=\xi_i$, whereas a constant asymptotic translation has
$M_{ij}\xi_j=0$ and is never removed by $Q_i=0$. Finally, on the constraint surface with $N\to1$,
$N^i\to0$, the Hamiltonian equals the ADM energy, so solving the constraints and imposing the
reference gauge identifies $H_{\mathrm{red}}=E_{\mathrm{ADM}}|_{\text{solved}}$ \cite{ref13}.
Physical observables commute with all proper constraint generators while evolving in asymptotic time
under $E_{\mathrm{ADM}}$.

\subsection{\texorpdfstring{Quantization and gravitational dressing}{Quantization and gravitational
dressing}}

We now quantize the coupled matter--gravity system. We first perform reduced phase-space
quantization on the reference section $Q_a=0$, obtaining the quantum stress operators,
operator-valued constrained fields, and interaction-picture Hamiltonian used for our explicit
calculations. We then introduce Dirac quantization on the enlarged kinematical space and use
gravitational dressing to connect the reduced description to arbitrary proper gauge sections. This
subsection thereby specifies what it means to describe the same experiment in different gauges; Sec.
III D then verifies, to the order relevant for entanglement, that the explicit calculation gives the
same prediction.

\subsubsection{\texorpdfstring{1. Reduced phase-space quantization}{1. Reduced phase-space
quantization}}

Quantizing the surviving canonical variables of Sec. III A imposes the canonical commutators
$[\hat\phi_\alpha(\mathbf x),\hat\Pi_\beta(\mathbf y)]=i\delta_{\alpha\beta}\delta^3(\mathbf
x-\mathbf y)$ and $[\hat h_{ij}^{\mathrm{TT}}(\mathbf x),\hat p_{kl}^{\mathrm{TT}}(\mathbf
y)]=i\Pi^{\mathrm{TT}}_{ij,kl}\delta^3(\mathbf x-\mathbf y)$ \cite{ref38}. In the perturbative Fock
representation, the reduced Hilbert space is

\begin{equation}
\label{eq:reduced-hilbert-space}
\mathcal H_{\mathrm{red}}=\mathcal F_A\otimes\mathcal F_B\otimes\mathcal F_{\mathrm{TT}}.
\end{equation}

Only the two TT polarizations enter as independent gravitational quantum modes; scalar and
longitudinal metric components are determined by the constraints and contribute no independent Fock
factors. We prepare the initial Cauchy state as the two-particle matter state of
Eq.~(\ref{eq:initial-matter-state}) tensored with the TT vacuum:

\begin{equation}
\label{eq:initial-reduced-state}
\varrho_{\mathrm{red}}(0)=\rho_0\otimes|0_{\mathrm{TT}}\rangle\langle0_{\mathrm{TT}}|.
\end{equation}

In the interaction picture, the TT field expands in creation and annihilation operators as

\begin{equation}
\label{eq:tt-mode-expansion}
\begin{aligned}
&\begin{aligned}[t]
h^{\mathrm{TT}}_{ij}(t,\mathbf x)={}&\sum_{\lambda=1,2}\int_{\mathbf k}\frac1{\sqrt{2k}}
\Bigl[e^\lambda_{ij}(\mathbf k)\,\beta_{\lambda\mathbf k}\,e^{-ikt+i\mathbf k\cdot\mathbf x}\\
&+e^{\lambda*}_{ij}(\mathbf k)\,\beta^\dagger_{\lambda\mathbf k}\,e^{ikt-i\mathbf k\cdot\mathbf
x}\Bigr],
\end{aligned}\\
&\begin{aligned}[t]
[\beta_{\lambda\mathbf k},\beta^\dagger_{\lambda'\mathbf
k'}]={}&\delta_{\lambda\lambda'}(2\pi)^3\delta^3(\mathbf k-\mathbf k'),
\end{aligned}
\end{aligned}
\end{equation}

\noindent where the polarization tensors obey $\sum_\lambda e_{ij}^{\lambda}(\mathbf
k)e_{kl}^{\lambda*}(\mathbf k)=\Pi^{\mathrm{TT}}_{ij,kl}(\mathbf k)$, with the projector of
Eq.~(\ref{eq:tt-projector}). The TT vacuum has zero mean and equal-time covariances

\begin{equation}
\label{eq:tt-vacuum-covariances}
\begin{aligned}
&\begin{aligned}[t]
&\langle h_{ij}^{\mathrm{TT}}(\mathbf k)h_{kl}^{\mathrm{TT}}(\mathbf k')\rangle_0
=(2\pi)^3\delta^3(\mathbf k+\mathbf k')\frac{\Pi^{\mathrm{TT}}_{ij,kl}}{2k},
\end{aligned}\\
&\begin{aligned}[t]
&\langle p_{ij}^{\mathrm{TT}}(\mathbf k)p_{kl}^{\mathrm{TT}}(\mathbf k')\rangle_0
=(2\pi)^3\delta^3(\mathbf k+\mathbf k')\frac{k\Pi^{\mathrm{TT}}_{ij,kl}}2,
\end{aligned}
\end{aligned}
\end{equation}

\noindent with vanishing symmetrized position--momentum covariance.

The gravitational sources are the normal-ordered free stress--energy tensors of the scalar fields,

\begin{equation}
\label{eq:scalar-stress-tensor}
\begin{aligned}
T_\alpha^{\mu\nu}={}&{:}\,\partial^\mu\phi_\alpha\partial^\nu\phi_\alpha\\
&-\tfrac12\eta^{\mu\nu}\bigl(\partial_\rho\phi_\alpha\partial^\rho\phi_\alpha
+m_\alpha^2\phi_\alpha^2\bigr)\,{:}\,.
\end{aligned}
\end{equation}

Inserting the mode expansion of Eq.~(\ref{eq:scalar-mode-expansion}) into
Eq.~(\ref{eq:scalar-stress-tensor}) and retaining the number-preserving $a^\dagger a$ terms gives
the exact one-particle matrix element $\langle\mathbf p'|T_\alpha^{\mu\nu}(t,\mathbf x)|\mathbf
p\rangle_\alpha=\tau_\alpha^{\mu\nu}(p',p)\,e^{i(E_{\alpha,\mathbf p'}-E_{\alpha,\mathbf
p})t-i(\mathbf p'-\mathbf p)\cdot\mathbf x}$, where $p^\mu=(E_{\alpha,\mathbf p},\mathbf
p)$ and $p'^\mu=(E_{\alpha,\mathbf p'},\mathbf p')$ are on-shell four-momenta ($p\cdot
p=-m_\alpha^2$) and the stress vertex is

\begin{equation}
\label{eq:one-particle-stress-vertex}
\tau_\alpha^{\mu\nu}(p',p)=
\frac{p'^\mu p^\nu+p'^\nu p^\mu-\eta^{\mu\nu}(p'\cdot p+m_\alpha^2)}
{2\sqrt{E_{\alpha,\mathbf p'}E_{\alpha,\mathbf p}}}.
\end{equation}

For $\mathbf p'=\mathbf p$, the vertex reduces to $(\tau^{00},\tau^{0i},\tau^{ij})=(E_{\mathbf
p},p^i,p^ip^j/E_{\mathbf p})$. Applying the spatial Fourier transform to the one-particle
restriction of Eq.~(\ref{eq:one-particle-restriction}) gives the momentum-transfer operator

\begin{equation}
\label{eq:stress-momentum-transfer}
\begin{aligned}
T^{\mu\nu}_\alpha(t,\mathbf k)
={}&\int_{\mathbf p}\tau^{\mu\nu}_\alpha(p+\mathbf k,p)\,
e^{i(E_{\alpha,\mathbf p+\mathbf k}-E_{\alpha,\mathbf p})t}\\
&\,|\mathbf p+\mathbf k\rangle_\alpha\langle\mathbf p|,
\end{aligned}
\end{equation}

\noindent which shifts the particle's momentum by $+\mathbf k$ and attaches the recoil phase
$e^{i(E_{\alpha,\mathbf p+\mathbf k}-E_{\alpha,\mathbf p})t}$.

Upon quantization, the constrained gravitational fields of
Eq.~(\ref{eq:constraint-and-multiplier-solutions}) become operators acting on the matter Hilbert
space:

\begin{equation}
\label{eq:constrained-field-operators}
\begin{aligned}
&\begin{aligned}[t]
&\widehat\psi(\mathbf k)=\frac{4\pi G}{k^2}\widehat\varepsilon(\mathbf k),
\end{aligned}\\
&\begin{aligned}[t]
&\widehat W_i(\mathbf k)=-\frac{8\pi G}{k^2}\left(\delta_{ij}-\frac{k_ik_j}{4k^2}\right)\widehat
j_j(\mathbf k),
\end{aligned}
\end{aligned}
\end{equation}

\noindent where $\widehat\varepsilon_\alpha=T_\alpha^{00}$, $\widehat j_\alpha^i=T_\alpha^{0i}$, and
$\widehat{\mathsf T}_\alpha^{ij}=T_\alpha^{ij}$.

Substituting the TT expansion of Eq.~(\ref{eq:tt-mode-expansion}) into
$H_{\mathrm{TT}}=-\tfrac{\kappa_g}{2}\int d^3x\,h_{ij}^{\mathrm{TT}}T^{ij}$ gives the
interaction-picture TT coupling

\begin{equation}
\label{eq:tt-emission-vertex}
\begin{aligned}
&\begin{aligned}[t]
H_{\mathrm{TT}}(t)&=\sum_{\lambda=1,2}\int_{\mathbf k}\Big[\mathsf v_{\lambda\mathbf
k}(t)\,\beta^\dagger_{\lambda\mathbf k}+\mathsf v^\dagger_{\lambda\mathbf
k}(t)\,\beta_{\lambda\mathbf k}\Big],
\end{aligned}\\
&\begin{aligned}[t]
\mathsf v_{\lambda\mathbf k}(t)
&=-\frac{\kappa_g}{2\sqrt{2k}}
\sum_{\alpha=A,B}\int_{\mathbf p}
e_{ij}^{\lambda *}(\mathbf k)\tau_\alpha^{ij}(p-\mathbf k,p)\\
&\qquad e^{i\Delta_\alpha(\mathbf p,\mathbf k)t}|\mathbf p-\mathbf k\rangle\langle\mathbf p|_\alpha,
\end{aligned}\\
&\begin{aligned}[t]
\Delta_\alpha(\mathbf p,\mathbf k)
&=E_{\alpha,\mathbf p-\mathbf k}+k-E_{\alpha,\mathbf p}.
\end{aligned}
\end{aligned}
\end{equation}

Inserting the quantized operators of Eq.~(\ref{eq:stress-momentum-transfer}) into
Eq.~(\ref{eq:constraint-interaction}), which is equivalent to evaluating $H_C$ with the
operator-valued fields of Eq.~(\ref{eq:constrained-field-operators}) (with same-species products
symmetrically ordered), yields the total interaction-picture Hamiltonian\footnote{We note that the same-species contributions
to the interaction Hamiltonian require a one-body renormalization prescription. We absorb the stationary
gravitational self-energy contributions into the physical particle dispersion relations.
As shown in Sec. V, the leading entanglement is independent of the remaining one-body Hamiltonian contributions.}

\begin{equation}
\label{eq:interaction-hamiltonian}
H_I(t)=H_C(t)+H_{\mathrm{TT}}(t).
\end{equation}

\subsubsection{\texorpdfstring{2. Dirac quantization and gravitational dressing}{2. Dirac
quantization and gravitational dressing}}

Reduced phase-space quantization solves the constraints classically on $Q_a=0$ before quantizing.
Alternatively, \textbf{Dirac quantization} \cite{ref22,ref38} starts on an enlarged kinematical
Hilbert space representing all canonical variables (lapse, shift, matter, TT modes, and the gauge
pairs $(Q_a,P_a)$) and imposes the first-class constraints as operator conditions selecting the
physical state space:

\begin{equation}
\label{eq:dirac-constraints}
\begin{aligned}
&\begin{aligned}[t]
&\hat p_N\Psi=-i\frac{\delta\Psi}{\delta N}=0,
\end{aligned}\\
&\begin{aligned}[t]
&\hat p_i^N\Psi=-i\frac{\delta\Psi}{\delta N^i}=0,
\end{aligned}\\
&\begin{aligned}[t]
&\widehat{\mathcal H}\Psi=0,
\end{aligned}\\
&\begin{aligned}[t]
&\widehat{\mathcal H}_i\Psi=0.
\end{aligned}
\end{aligned}
\end{equation}

The primary conditions in Eq.~(\ref{eq:dirac-constraints}) eliminate independent dependence on $N$
and $N^i$, while the secondary constraints determine how $\Psi$ depends on the gauge coordinates
$Q_a$ from its values on the reference section $Q_a=0$. To make this explicit, we work in the
adapted canonical representation in which $\hat Q_a$ act by multiplication and
$\hat P_a=-i\delta/\delta Q_a$ (since $Q_0=\tfrac12\nabla^{-2}p_{ii}$ involves the momentum trace,
passing from the metric representation to $\Psi[Q,z]$ entails a Fourier-type change of
representation in the scalar sector). Here $z$ denotes configuration variables for the retained
matter and TT modes.

In Dirac quantization, the naive kinematical inner product diverges on physical states, and the
physical inner product inherited from the reference section removes this redundancy \cite{ref38}.
Consider a matter and TT configuration $z_{\mathrm{ref}}$ on the reference section $Q_a=0$. The
physical wavefunctional $\Psi$ evaluated there defines the reduced wavefunctional at the same
configuration, and the physical inner product is defined as

\begin{equation}
\label{eq:physical-inner-product}
\begin{aligned}
&\begin{aligned}[t]
&\psi_{\mathrm{red}}(z_{\mathrm{ref}})\equiv\Psi[0,z_{\mathrm{ref}}],
\end{aligned}\\
&\begin{aligned}[t]
&\langle\Psi_1,\Psi_2\rangle_{\mathrm{phys}}
\equiv
\langle\psi_{1,\mathrm{red}},\psi_{2,\mathrm{red}}\rangle_{\mathrm{red}}.
\end{aligned}
\end{aligned}
\end{equation}

An operator $\hat O_{\mathrm d}$ acting on the enlarged space is a \textbf{quantum Dirac observable}
if it maps physical states to physical states, meaning $[\hat C,\hat O_{\mathrm d}]\Psi=0$ for every
constraint $\hat C$ in Eq.~(\ref{eq:dirac-constraints}) and every physical state $\Psi$
\cite{ref38}.

To connect observables in the reference gauge to an arbitrary gauge representation, consider first
the classical constrained phase space. Let $X=(Q,P,z)$ be a point on the constraint surface where
each orbit of the decaying transformations of Sec. III B intersects the reference section $Q_a=0$
uniquely. The \textbf{return map} $\mathcal R$ follows the proper orbit through $X$ to its unique
reference representative $\mathcal R(X)=(0,P_{\mathrm{phys}},z_{\mathrm{phys}}(X))$. Following the
orbit transforms $z$ along with $Q$, so $z_{\mathrm{phys}}(X)$ generally differs from $z$. For any
function $f$ of the reduced variables, the extension

\begin{equation}
\label{eq:gauge-return-map}
\begin{aligned}
&\begin{aligned}[t]
&F_f(X)=f\big(\mathcal R(X)\big)=f\big(z_{\mathrm{phys}}(X)\big),
\end{aligned}\\
&\begin{aligned}[t]
&\mathcal R(gX)=\mathcal R(X)\ \ \text{for proper }g
\end{aligned}\\
&\begin{aligned}[t]
&\Longrightarrow\quad
F_f(gX)=F_f(X),
\end{aligned}
\end{aligned}
\end{equation}

\noindent is a relational (complete) Dirac observable \cite{ref44}: it reads the value of $f$
anchored to the asymptotic frame, asymptotic clock, maximal slicing, and spatial gauge $F_i=0$ of
Sec. III A.

The quantum counterpart of the return map of Eq.~(\ref{eq:gauge-return-map}) is
\textbf{gravitational dressing} \cite{ref17,ref18,ref19}, which reconstructs a constraint-satisfying
state $\Psi[Q,z]$ from its reduced data $\psi(z)$ at $Q=0$. For the leading matter-sourced
constraints $\hat C_a^m=\hat P_a-\kappa_g\hat J_a$ of Eq.~(\ref{eq:linearized-constraints}),
treating a reduced wavefunctional $\psi(z)$ as initially $Q$-independent ($\hat P_a\psi=0$), define

\begin{equation}
\label{eq:first-order-dressing}
\begin{aligned}
&\begin{aligned}[t]
&D[Q]=\int d^3x\left(\frac12Q_0\varepsilon+Q_ij_i\right),
\end{aligned}\\
&\begin{aligned}[t]
&E_m=1+i\kappa_gD+O(\kappa_g^2).
\end{aligned}
\end{aligned}
\end{equation}

Since $\hat J_a$ is independent of $Q_a$ at this order, $\delta D/\delta Q_a=\hat J_a$, and direct
differentiation confirms

\begin{equation*}
\hat C_a^m(E_m\psi)=O(\kappa_g^2).
\end{equation*}

The same dressing also gives a physical representative of a reduced detector observable. Note that
every reduced observable $O_{\mathrm{red}}$, trivially extended to the kinematical space, commutes
with $\hat P_a$, and since $E_m^\dagger\hat C_a^m E_m=\hat P_a+O(\kappa_g^2)$, its dressed
representative $O_{\mathrm d}=E_m O_{\mathrm{red}}E_m^\dagger$ commutes with the matter-sourced
constraints through first order in $\kappa_g$.

The dressing in Eq.~(\ref{eq:first-order-dressing}), $D=D_{1,A}+D_{1,B}$, cancels the matter source
of each species in the constraints. The full Einstein constraints also contain terms quadratic in
the gravitational perturbations, present even in vacuum. Applying the full constraints to $E_m\psi$
therefore leaves a purely gravitational term at order $\kappa_g$. Canceling this term requires a
gravitational contribution $D_{1,g}$ to the first-order dressing, so $D_1=D_{1,g}+D_{1,A}+D_{1,B}$.
We leave $D_{1,g}$ implicit because at order $\kappa_g^2$ it can pair with at most one matter vertex
and hence cannot couple $A$ to $B$.

More generally, let $E_t$ denote the completed physical reconstruction map at time $t$ from the
reduced Hilbert space $\mathcal H_{\mathrm{red}}$ of Eq.~(\ref{eq:reduced-hilbert-space}) onto the
physical subspace of Dirac quantization, normalized on the reference section by $E_t|_{Q=0}=1$. By
Eq.~(\ref{eq:physical-inner-product}), $E_t$ is an isometry with respect to the physical inner
product:

\begin{equation*}
\langle E_t\psi_1,E_t\psi_2\rangle_{\mathrm{phys}}=\langle\psi_1,\psi_2\rangle_{\mathrm{red}},
\qquad
E_t^\dagger E_t=1_{\mathrm{red}}.
\end{equation*}

A reduced state evolves as $\psi_{\mathrm{red}}(t)=U_{\mathrm{red}}\psi_{\mathrm{red}}(0)$, and its
physical representative is $\Psi(t)=E_t\psi_{\mathrm{red}}(t)$. Inserting $E_i^\dagger
E_i=1_{\mathrm{red}}$ between the reduced evolution and the initial state gives

\begin{equation*}
\begin{aligned}
\Psi(t_f)&=E_fU_{\mathrm{red}}\psi_{\mathrm{red}}(0)
=E_fU_{\mathrm{red}}E_i^\dagger E_i\psi_{\mathrm{red}}(0)\\
&=E_fU_{\mathrm{red}}E_i^\dagger\,\Psi(t_i),
\end{aligned}
\end{equation*}

\noindent so on the physical subspace the evolution in the constrained description is
$E_fU_{\mathrm{red}}E_i^\dagger$. Conversely, let $|\Psi_i\rangle=E_i|\psi_i\rangle$ (at $t_i=0$)
and $|\Psi_f\rangle=E_f|\psi_f\rangle$ (at $t_f$) represent reduced preparation and readout states.
An evolution operator $U_{\mathrm{cov}}$ obtained in another gauge description (different from the
reduced description) gives the transition amplitudes
$\langle\Psi_f|U_{\mathrm{cov}}|\Psi_i\rangle_{\mathrm{phys}}=\langle\psi_f|E_f^\dagger
U_{\mathrm{cov}}E_i|\psi_i\rangle_{\mathrm{red}}$, and therefore reproduces the reduced predictions
when it satisfies the matching condition $E_f^\dagger U_{\mathrm{cov}}E_i=U_{\mathrm{red}}$.
Together these specify the dressing dictionary between the reduced and matched constrained
descriptions:

\begin{equation}
\label{eq:endpoint-embedding}
\begin{aligned}
&\begin{aligned}[t]
&\rho_i^{\mathrm{cov}}=E_i\,\varrho_{\mathrm{red}}(0)\,E_i^\dagger,
\end{aligned}\\
&\begin{aligned}[t]
&U_{\mathrm{cov}}=E_f\,U_{\mathrm{red}}\,E_i^\dagger,
\end{aligned}\\
&\begin{aligned}[t]
&O^{\mathrm{cov}}=E_f\,O_{\mathrm{red}}\,E_f^\dagger.
\end{aligned}
\end{aligned}
\end{equation}

Whenever the matching condition holds, evaluating any physical detector expectation value over the
physical subspace yields exact equality of all predicted probabilities:

\begin{equation}
\label{eq:physical-trace-identity}
\begin{aligned}
&\operatorname{Tr}_{\mathrm{phys}}\!\left(O^{\mathrm{cov}}U_{\mathrm{cov}}\rho_i^{\mathrm{cov}}U_{\mathrm{cov}}^\dagger\right)\\
&\quad=\operatorname{Tr}_{\mathrm{red}}\!\left(O_{\mathrm{red}}U_{\mathrm{red}}\varrho_{\mathrm{red}}(0)U_{\mathrm{red}}^\dagger\right).
\end{aligned}
\end{equation}

\subsection{\texorpdfstring{Proper-gauge invariance of the leading entanglement}{Proper-gauge
invariance of the leading entanglement}}

Section III C reduces gauge invariance to the matching condition $E_f^\dagger
U_{\mathrm{cov}}E_i=U_{\mathrm{red}}$ behind Eq.~(\ref{eq:physical-trace-identity}). Because the
leading negativity depends only on the order-$G$ amplitudes in the partial-transpose block of Sec. V
A, we verify matching for those amplitudes here. Specifically, we first establish the gauge invariance
of the first-order interaction and then argue that the potential second-order dressing terms
drop out of the entanglement measurement.

\subsubsection{\texorpdfstring{1. Finite-time Ward identity and gauge invariance of exchange and
emission}{1. Finite-time Ward identity and gauge invariance of exchange and emission}}

In the interaction picture, comparing a covariant evolution operator $U_{\mathrm{cov}}$ against
$U_{\mathrm{red}}$ via Eq.~(\ref{eq:endpoint-embedding}) involves $(E_f^I)^\dagger
U_{\mathrm{cov}}^I E_i^I$. Retaining the linear matter--gravity interaction
$-\tfrac{\kappa_g}{2}\int d^3x\,h_{\mu\nu}T^{\mu\nu}$ and the matter dressing $D$ of
Eq.~(\ref{eq:first-order-dressing}), we have $U_{\mathrm{cov}}^I=1+i\kappa_g S_1+O(\kappa_g^2)$,
$E_i^I=1+i\kappa_g D(t_i)+O(\kappa_g^2)$, and $(E_f^I)^\dagger=1-i\kappa_g D(t_f)+O(\kappa_g^2)$,
where $S_1=\tfrac12\int_{t_i}^{t_f}dt\,d^3x\,h_{\mu\nu}T^{\mu\nu}$. Expanding to first order gives

\begin{equation*}
\begin{aligned}
(E_f^I)^\dagger U_{\mathrm{cov}}^I E_i^I
&=1+i\kappa_g\big[S_1-D(t_f)+D(t_i)\big]\\
&\quad+O(\kappa_g^2).
\end{aligned}
\end{equation*}

Under the proper gauge shift $\delta_\xi h_{\mu\nu}=\partial_\mu\xi_\nu+\partial_\nu\xi_\mu$ with
the falloff of Sec. III B (allowing $\xi^\mu$ to remain nonzero at $t_i$ and $t_f$), the on-shell
conservation $\partial_\mu T^{\mu\nu}=0$ and the symmetry of $T^{\mu\nu}$ give

\begin{equation}
\label{eq:bulk-gauge-variation}
\begin{aligned}
&\begin{aligned}[t]
\delta_\xi S_1
&=\int_{t_i}^{t_f}dt\,d^3x\,\left[\partial_\mu(\xi_\nu T^{\mu\nu})-\xi_\nu\partial_\mu
T^{\mu\nu}\right]\\
&=b_\xi(t_f)-b_\xi(t_i),
\end{aligned}\\
&\begin{aligned}[t]
b_\xi(t)&=\int d^3x\,\xi_\nu T^{0\nu}(t,\mathbf x),
\end{aligned}
\end{aligned}
\end{equation}

\noindent where the spatial surface integral vanishes. For the endpoint dressing $D(t)$, writing the
linearized ADM momentum as $p_{ij}=\dot h_{ij}-\partial_ih_{0j}-\partial_jh_{0i}-\delta_{ij}(\dot
h_{kk}-2\partial_kh_{0k})$ and substituting $\delta_\xi h_{ij}=\partial_i\xi_j+\partial_j\xi_i$ and
$\delta_\xi h_{0i}=\dot\xi_i+\partial_i\xi_0$ gives $\delta_\xi
p_{ij}=2(\delta_{ij}\nabla^2-\partial_i\partial_j)\xi_0$, with trace $\delta_\xi
p_{ii}=4\nabla^2\xi_0$; similarly, $\delta_\xi F_i=M_{ij}\xi_j$. We then obtain

\begin{equation}
\label{eq:dressing-gauge-variation}
\begin{aligned}
&\begin{aligned}[t]
&\delta_\xi Q_0=2\xi_0,
\end{aligned}\\
&\begin{aligned}[t]
&\delta_\xi Q_i=\xi_i,
\end{aligned}\\
&\begin{aligned}[t]
&\delta_\xi D(t)=\int d^3x\,(\xi_0\varepsilon+\xi_ij_i)=b_\xi(t),
\end{aligned}\\
&\begin{aligned}[t]
&\xi_0=-\xi^0.
\end{aligned}
\end{aligned}
\end{equation}

Combining Eqs.~(\ref{eq:bulk-gauge-variation}) and (\ref{eq:dressing-gauge-variation}) gives the
\textbf{finite-time endpoint Ward identity}:

\begin{equation}
\label{eq:endpoint-ward-identity}
\boxed{\;\ell\equiv S_1-D(t_f)+D(t_i),\qquad\delta_\xi\ell=0.\;}
\end{equation}

\noindent The endpoint dressings cancel the boundary variation of the bulk
interaction, both for temporal re-slicings ($\xi_0$) and for spatial diffeomorphisms ($\xi_i$), even
when $\xi^\mu$ is nonzero at preparation and detection.

We now apply Eq.~(\ref{eq:endpoint-ward-identity}) to mutual exchange and to single-graviton
emission. The exchange amplitude and the emission probability are of order $G$, while the emission
amplitude is of order $\kappa_g$. Let $\Phi=(h_{\mu\nu},p_{ij})$ collect the gravitational field and
momentum histories over $[t_i,t_f]$, and write a proper gauge transformation as
$\delta_\xi\Phi=R\xi$, where $(R\xi)_{h_{\mu\nu}}=\partial_\mu\xi_\nu+\partial_\nu\xi_\mu$ and
$(R\xi)_{p_{ij}}=2(\delta_{ij}\nabla^2-\partial_i\partial_j)\xi_0$. For each species $\alpha$, the
completed vertex $\ell_\alpha[\Phi]=S_{1,\alpha}-D_\alpha(t_f)+D_\alpha(t_i)$ is linear in $\Phi$
and satisfies $\ell_\alpha[R\xi]=0$ by Eq.~(\ref{eq:endpoint-ward-identity}).

The reference gauge $\Phi_{\mathrm{ref}}$ and another arbitrary gauge $\Phi_\chi$ (for example, a
covariant gauge such as de Donder gauge with matched boundary conditions) representing the same
off-shell gravitational history differ by a pure-gauge shift $\Phi_\chi=\Phi_{\mathrm{ref}}+R\eta$.
By Eq.~(\ref{eq:endpoint-ward-identity}), the completed vertex takes the identical value on both
sections:
$\ell_\alpha[\Phi_\chi]=\ell_\alpha[\Phi_{\mathrm{ref}}]+\ell_\alpha[R\eta]=\ell_\alpha[\Phi_{\mathrm{ref}}]$. Consequently, for any properly dressed Gaussian gravitational state, we have $\langle\ell_A[\Phi_\chi]\ell_B[\Phi_\chi]\rangle=\langle\ell_A[\Phi_{\mathrm{ref}}]\ell_B[\Phi_{\mathrm{ref}}]\rangle$, which can also be written in terms of the gauge-fixed two-point functions $\mathscr D_\chi$ and $\mathscr D_{\mathrm{ref}}$:

\begin{equation}
\label{eq:exchange-gauge-invariance}
\ell_A\big(\mathscr D_\chi-\mathscr D_{\mathrm{ref}}\big)\ell_B=0.
\end{equation}

\noindent On the reference section \(Q_a=0\), the endpoint dressings vanish and the canonical one-form
reduces to that of the matter and TT variables by Eq.~(\ref{eq:gravitational-symplectic-form}). In the ADM phase-space path integral,
the lapse perturbation and shift enter as Lagrange multipliers. Integrating them out imposes the
linearized Hamiltonian and momentum constraints, whose solutions yield the reduced Hamiltonian derived in Appendix~\ref{app:reduced-adm}.
This establishes the gauge invariance of the mutual exchange. Similarly, for
first-order single-graviton emission into an on-shell mode, Eq.~(\ref{eq:endpoint-ward-identity})
decouples pure-gauge polarizations, and since a physical TT mode obeys $Q_a=0$, the endpoint
dressing $D$ vanishes on it, leaving the bulk TT emission amplitude independent of the gauge
section.

\subsubsection{\texorpdfstring{2. Sufficiency of first-order dressing and invariance of the leading
negativity}{2. Sufficiency of first-order dressing and invariance of the leading negativity}}

At order $\kappa_g^2\sim G$, the full dressing $E=1+i\kappa_gD_1+\kappa_g^2E^{(2)}+\cdots$ could in
principle introduce a new two-species generator $D_{2,AB}$. Since the two scalar species are
minimally coupled through separate actions, however, every term in the constraints expanded in
$\kappa_g$ contains at most one matter species. Imposing the constraints on $E\psi$ at order
$\kappa_g^2$, the only mixed terms come from the first-order matter source $-J_{a,\alpha}$ of one
species acting on the first-order dressing of the other. With $\partial_a=\delta/\delta Q_a(\mathbf
x)$ and $\partial_aD_{1,\alpha}=J_{a,\alpha}$, commutativity of the two species gives

\begin{equation}
\label{eq:mixed-dressing-derivative}
\partial_aE^{(2)}_{AB}
=-J_{a,A}D_{1,B}-J_{a,B}D_{1,A}
=-\partial_a\!\left(D_{1,A}D_{1,B}\right).
\end{equation}

Since $D_{1,\alpha}$ vanishes at $Q=0$, Eq.~(\ref{eq:mixed-dressing-derivative}) implies
$E^{(2)}_{AB}=-D_{1,A}D_{1,B}$, which was already accounted for in the mutual exchange process, and
everything else in $E^{(2)}$ involves at most one matter species or is purely gravitational.

After tracing out the TT vacuum, the remaining $E^{(2)}$ terms therefore provide one-body
corrections of the form $X\rho_0+\rho_0Y$, with $X=X_A\otimes I+I\otimes X_B$ and likewise for $Y$
(pure-gravity factors cancel upon normalization). All such one-body corrections drop identically out
of the leading partial-transpose block governing $\mathcal N(\rho_{\mathrm{det}})$. To see this,
consider a pure product input $\rho_0=|00\rangle\langle00|$ in a local orthonormal basis
$\{|0\rangle_\alpha,|1\rangle_\alpha\}$ (for Eq.~(\ref{eq:initial-matter-state}),
$|0\rangle_\alpha=|+_x\rangle_\alpha$ and $|1\rangle_\alpha=|-_x\rangle_\alpha$). Since
$\rho_0^{T_B}=\rho_0$, the partial transpose has one eigenvalue $1$ and a threefold-degenerate
eigenvalue $0$ on the orthogonal subspace projected by $P_\perp=I-\rho_0$, spanned by $|01\rangle$,
$|10\rangle$, and $|11\rangle$. By degenerate perturbation theory, the order-$G$ shifts of these
zero eigenvalues, and hence the leading negativity, are determined solely by the restriction
$P_\perp(\delta\rho_{\mathrm{det}})^{T_B}P_\perp$. For any one-body sums $X=X_A\otimes I+I\otimes
X_B$ and $Y=Y_A\otimes I+I\otimes Y_B$, we have the \textbf{null-block identity}:

\begin{equation}
\label{eq:partial-transpose-null-identity}
P_\perp\big(X\rho_0+\rho_0 Y\big)^{T_B}P_\perp=0.
\end{equation}

Finally, because the gravitational action depends on perturbations through $\kappa_g h_{\mu\nu}$ and
the TT vacuum is invariant under the parity $(\kappa_g,h,p)\to(-\kappa_g,-h,-p)$, odd powers of
$\kappa_g$ vanish from all matter probabilities. Hence the leading negativity agrees across every
admitted linear gauge section $\chi$ up to corrections of order $G^2$:

\begin{equation}
\label{eq:negativity-gauge-invariance}
\mathcal N_\chi(\rho_{\mathrm{det}})-\mathcal N_{\mathrm{ref}}(\rho_{\mathrm{det}})=O(G^2).
\end{equation}

At order $G$, the TT and constraint contributions to the entangling amplitude are \emph{separately}
invariant under proper gauge transformations. Indeed, applying the TT projector of
Eq.~(\ref{eq:tt-projector}) gives

\begin{equation}
\label{eq:tt-gauge-invariance}
\delta_\xi h^{\mathrm{TT}}_{ij}=\Pi^{\mathrm{TT}}_{ij,kl}(\partial_k\xi_l+\partial_l\xi_k)=0,
\end{equation}

\noindent and $\delta_\xi p^{\mathrm{TT}}_{ij}=0$ likewise. Since $D[Q]$ has no TT component and the
quadratic action does not couple TT to non-TT modes, Eq.~(\ref{eq:tt-gauge-invariance}) makes the TT
exchange and emission amplitudes the same in every admitted linear section. The remaining constraint
contribution is therefore separately proper-gauge invariant as well. Both constraint-mediated (including Newtonian) and
TT-mediated entanglement are thus physical predictions of the EFT at order $G$.

\section{\texorpdfstring{Finite-time gravitational dynamics}{Finite-time gravitational dynamics}}

We now compute the conditional two-particle state $\rho_{\mathrm{det}}$ from the interaction
Hamiltonian of Eq.~(\ref{eq:interaction-hamiltonian}). Starting from the initial state
$\varrho_{\mathrm{red}}(0)$ of Eq.~(\ref{eq:initial-reduced-state}), we expand the
interaction-picture evolution through order $\kappa_g^2$, trace out the TT modes, and project onto
the selected outgoing modes.

Recall that $H_I=H_{\mathrm{TT}}+H_C$, where $H_{\mathrm{TT}}$ is linear in the TT field and of
order $\kappa_g$, whereas $H_C$ is of order $\kappa_g^2$. Organizing the Dyson expansion by powers
of $\kappa_g$, we obtain

\begin{equation}
\label{eq:dyson-expansion}
\begin{aligned}
U&=1+U_1+U_2+O(\kappa_g^3),\\
U_1&=-i\int_0^{t_f}dt\,H_{\mathrm{TT}}(t),\\
U_2&=-i\int_0^{t_f}dt\,H_C(t)\\
&\quad-\int_0^{t_f}dt\int_0^t dt'\,H_{\mathrm{TT}}(t)H_{\mathrm{TT}}(t').
\end{aligned}
\end{equation}

With $\varrho\equiv\varrho_{\mathrm{red}}(0)$, the evolved joint state is $U\varrho
U^\dagger=\varrho+U_1\varrho+\varrho U_1^\dagger+U_2\varrho+\varrho U_2^\dagger+U_1\varrho
U_1^\dagger+O(\kappa_g^3)$. The terms linear in $U_1$ contain a single TT creation or annihilation
operator and vanish under the TT trace. The remaining corrections separate into two channels: the
one-graviton emission gain from $U_1\varrho U_1^\dagger$ and the vacuum-channel correction from
$U_2\varrho+\varrho U_2^\dagger$. The latter is determined by the no-graviton amplitude $\mathcal
U_0=\langle0_{\mathrm{TT}}|U|0_{\mathrm{TT}}\rangle$.

For single-graviton emission into the mode $(\lambda,\mathbf k)$, integrating the vertex of
Eq.~(\ref{eq:tt-emission-vertex}) over $[0,t_f]$ defines the matter jump operator, governed by the
finite-time kernel $\mathcal A_{t_f}$:

\begin{equation}
\label{eq:graviton-jump-operator}
\begin{aligned}
&\begin{aligned}[t]
&L_{\lambda\mathbf k}=-i\int_0^{t_f}dt\,\mathsf v_{\lambda\mathbf k}(t)
=L_{A,\lambda\mathbf k}\otimes I+I\otimes L_{B,\lambda\mathbf k},
\end{aligned}\\
&\begin{aligned}[t]
&\mathcal A_{t_f}(z)=\int_0^{t_f}dt\,e^{izt}=t_f\,e^{izt_f/2}\operatorname{sinc}(zt_f/2),
\end{aligned}
\end{aligned}
\end{equation}

\noindent where $\operatorname{sinc}x=\sin x/x$ and the one-body operator $L_{\alpha,\lambda\mathbf
k}$ carries the factor $\mathcal A_{t_f}(\Delta_\alpha(\mathbf p,\mathbf k))$ in its momentum
integrand. Although energy conservation forbids asymptotic single-graviton emission by a freely
propagating massive particle, the finite-time emission amplitude is generally nonzero for the
initial TT-vacuum preparation considered here. The vacuum contraction $\langle0_{\mathrm{TT}}|\beta_{\lambda\mathbf
k}\beta^\dagger_{\lambda'\mathbf k'}|0_{\mathrm{TT}}\rangle$ identifies the emitted mode on the ket
and the bra, so we have $\operatorname{Tr}_{\mathrm{TT}}(U_1\varrho
U_1^\dagger)=\sum_\lambda\int_{\mathbf k}L_{\lambda\mathbf k}\rho_0L_{\lambda\mathbf k}^\dagger$.

In the vacuum channel, define $\mathsf K_C=\int_0^{t_f}dt\,H_C(t)$.
Contracting the two TT operators in Eq.~(\ref{eq:dyson-expansion}) keeps only the process in which a
graviton created at $t'$ is reabsorbed at $t>t'$, so that $\mathcal U_0=1-i\mathsf K_C-\mathsf V_{\mathrm{TT}}+O(G^2)$, where

\begin{equation}
\label{eq:tt-exchange-and-loss}
\begin{aligned}
&\begin{aligned}[t]
\mathsf V_{\mathrm{TT}}&=
\sum_{\lambda=1,2}\int_{\mathbf k}\int_0^{t_f}dt\int_0^t dt'\,
\mathsf v_{\lambda\mathbf k}^{\dagger}(t)\mathsf v_{\lambda\mathbf k}(t'),
\end{aligned}\\
&\begin{aligned}[t]
\Gamma_{\mathrm{TT}}&=\mathsf V_{\mathrm{TT}}+\mathsf V_{\mathrm{TT}}^\dagger
=\sum_{\lambda=1,2}\int_{\mathbf k}L_{\lambda\mathbf k}^{\dagger}L_{\lambda\mathbf k},
\end{aligned}\\
&\begin{aligned}[t]
\qquad
\mathsf K_{\mathrm{TT}}=\frac{\mathsf V_{\mathrm{TT}}-\mathsf V_{\mathrm{TT}}^\dagger}{2i},
\end{aligned}
\end{aligned}
\end{equation}

\noindent where we have also
introduced $\Gamma_{\mathrm{TT}}$ and $\mathsf K_{\mathrm{TT}}$ by
splitting $\mathsf V_{\mathrm{TT}}$ into its Hermitian and anti-Hermitian parts,
$\Gamma_{\mathrm{TT}}/2$ and $i\mathsf K_{\mathrm{TT}}$, respectively. The Hermitian operator
$\mathsf K_{\mathrm{TT}}$ generates virtual TT exchange between the two species together with each
particle's finite-time radiative self-energy.  With $\mathsf K=\mathsf K_C+\mathsf
K_{\mathrm{TT}}$, the two channels combine into the trace-preserving
inclusive matter state

\begin{equation*}
\begin{aligned}
\rho_{\mathrm{matter}}(t_f)
&=\rho_0-i[\mathsf K,\rho_0]\\
&+\sum_{\lambda=1,2}\int_{\mathbf k}\biggl[
L_{\lambda\mathbf k}\rho_0L_{\lambda\mathbf k}^{\dagger}
-\frac12\{L_{\lambda\mathbf k}^{\dagger}L_{\lambda\mathbf k},\rho_0\}
\biggr]\\
&+O(G^2).
\end{aligned}
\end{equation*}

Projecting onto the selected modes and normalizing as in Eq.~(\ref{eq:selected-density-matrix})
yields

\begin{equation}
\label{eq:selected-matter-channel}
\begin{aligned}
&\begin{aligned}[t]
\widetilde\rho_{\mathrm{sel}}&=P_{\mathrm{sel}}\Bigg\{
\rho_0-i[\mathsf K,\rho_0]
+\sum_{\lambda=1,2}\int_{\mathbf k}\biggl[
L_{\lambda\mathbf k}\rho_0L_{\lambda\mathbf k}^{\dagger}\\
&\qquad-\frac12\{L_{\lambda\mathbf k}^{\dagger}L_{\lambda\mathbf k},\rho_0\}
\biggr]\Bigg\}P_{\mathrm{sel}}+O(G^2),
\end{aligned}\\
&\begin{aligned}[t]
\rho_{\mathrm{det}}&=\rho_0+\delta\widetilde\rho_{\mathrm{sel}}
-\rho_0\operatorname{Tr}\delta\widetilde\rho_{\mathrm{sel}}+O(G^2),
\end{aligned}
\end{aligned}
\end{equation}

\noindent where $\delta\widetilde\rho_{\mathrm{sel}}=\widetilde\rho_{\mathrm{sel}}-\rho_0$.

Introducing the complementary projector $Q_{\mathrm{sel}}=I-P_{\mathrm{sel}}$ and inserting
$I=P_{\mathrm{sel}}+Q_{\mathrm{sel}}$ inside $L^\dagger L$, we decompose

\begin{equation}
\label{eq:emission-recoil-split}
\begin{aligned}
&\begin{aligned}[t]
&M_{\lambda\mathbf k}=P_{\mathrm{sel}}L_{\lambda\mathbf k}P_{\mathrm{sel}},
\end{aligned}\\
&\begin{aligned}[t]
&B_{\lambda\mathbf k}=P_{\mathrm{sel}}L_{\lambda\mathbf k}^{\dagger}
Q_{\mathrm{sel}}L_{\lambda\mathbf k}P_{\mathrm{sel}}\ge0,
\end{aligned}\\
&\begin{aligned}[t]
&P_{\mathrm{sel}}L_{\lambda\mathbf k}^\dagger L_{\lambda\mathbf k}P_{\mathrm{sel}}
=M_{\lambda\mathbf k}^\dagger M_{\lambda\mathbf k}+B_{\lambda\mathbf k}.
\end{aligned}
\end{aligned}
\end{equation}

\noindent Here $M_{\lambda\mathbf k}$ is the amplitude to emit a graviton while both particles
remain in the selected modes, and $B_{\lambda\mathbf k}$ measures emission in which at least one
particle recoils out of the selected span. Substituting Eq.~(\ref{eq:emission-recoil-split}) into
Eq.~(\ref{eq:selected-matter-channel}), we find that the contributions of $M\rho_0M^\dagger$ and
$-\tfrac12\{M^\dagger M,\rho_0\}$ cancel under the trace, leaving only the rejected recoil:

\begin{equation}
\label{eq:selection-probability}
p_{\mathrm{sel}}=1-\sum_{\lambda=1,2}\int_{\mathbf k}
\operatorname{Tr}(B_{\lambda\mathbf k}\rho_0)+O(G^2).
\end{equation}

\section{\texorpdfstring{Entanglement of the selected modes}{Entanglement of the selected modes}}

We now reduce the leading negativity of Eq.~(\ref{eq:partial-transpose-negativity}) to a compact
matrix block and evaluate it for a benchmark configuration and at a stationary zero of the
constraint entangler.

\subsection{\texorpdfstring{Leading partial-transpose block}{Leading partial-transpose block}}

Work in the local input basis $|0\rangle_\alpha=|+_x\rangle_\alpha$ and
$|1\rangle_\alpha=|-_x\rangle_\alpha$ of Eq.~(\ref{eq:initial-matter-state}), in which the initial
state is $\rho_0=|00\rangle\langle00|$, and write $\rho_{\mathrm{det}}=\rho_0+\delta\rho+O(G^2)$
with
$\delta\rho=\delta\widetilde\rho_{\mathrm{sel}}-\rho_0\operatorname{Tr}\delta\widetilde\rho_{\mathrm{sel}}$.
The product input gives $\rho_0^{T_B}=\rho_0$, whose zero eigenvalue is threefold degenerate on the span of
$|01\rangle$, $|10\rangle$, and $|11\rangle$; degenerate perturbation theory then implies that any negative
eigenvalue of $\rho_{\mathrm{det}}^{T_B}$ is determined solely by projecting $\delta \rho^{T_B}$ onto this
three-dimensional null subspace. Using $\langle ij|\delta\rho^{T_B}|mn\rangle=\langle in|\delta\rho|mj\rangle$, we obtain the block

\begin{equation}
\label{eq:partial-transpose-null-block}
\begin{aligned}
&\mathsf D=
\begin{pmatrix}
\delta\rho_{01,01}&\delta\rho_{00,11}&\delta\rho_{01,11}\\
\delta\rho_{11,00}&\delta\rho_{10,10}&\delta\rho_{11,10}\\
\delta\rho_{11,01}&\delta\rho_{10,11}&\delta\rho_{11,11}
\end{pmatrix}.
\end{aligned}
\end{equation}

Inserting $\rho_0=|00\rangle\langle00|$ into Eq.~(\ref{eq:selected-matter-channel}), for any two
selected basis states $|x\rangle,|y\rangle$, we have

\begin{equation*}
\begin{aligned}
\delta\rho_{xy}={}&-i\langle x|\mathsf K|00\rangle\delta_{y,00}
+i\,\delta_{x,00}\langle00|\mathsf K|y\rangle\\
&-\delta_{x,00}\delta_{y,00}\operatorname{Tr}\delta\widetilde\rho_{\mathrm{sel}}\\
&+\sum_{\lambda=1,2}\int_{\mathbf k}\Bigl[
\langle x|L_{\lambda\mathbf k}|00\rangle\langle y|L_{\lambda\mathbf k}|00\rangle^*\\
&\qquad-\tfrac12\langle x|L_{\lambda\mathbf k}^\dagger L_{\lambda\mathbf k}|00\rangle\delta_{y,00}\\
&\qquad-\tfrac12\delta_{x,00}\langle00|L_{\lambda\mathbf k}^\dagger L_{\lambda\mathbf
k}|y\rangle\Bigr].
\end{aligned}
\end{equation*}

Several simplifications arise upon restricting the partial transpose to its unperturbed null subspace.
By Eq.~(\ref{eq:partial-transpose-null-identity}), all one-body Hamiltonian contributions, including gravitational self-interactions, drop
out of this block. The normalization correction likewise vanishes upon projection, while recoil outside
the selected modes affects the selection probability but does not contribute to the leading negativity.
The block $\mathsf D$ then reduces to the simple form

\begin{equation}
\label{eq:leading-entanglement-block}
\mathsf D=
\begin{pmatrix}
\nu_B&i\mathcal E^*-\gamma_{\mathrm{cross}}^*/2&0\\
-i\mathcal E-\gamma_{\mathrm{cross}}/2&\nu_A&0\\
0&0&0
\end{pmatrix},
\end{equation}
where $\mathcal E=\mathcal E_C+\mathcal E_{\mathrm{TT}}$ and

\begin{equation*}
\begin{aligned}
&\begin{aligned}[t]
&\nu_\alpha=\sum_{\lambda=1,2}\int_{\mathbf k}\big|\langle1|L_{\alpha,\lambda\mathbf
k}|0\rangle\big|^2,
\end{aligned}\\
&\begin{aligned}[t]
&\mathcal E_C=\langle11|\mathsf K_C|00\rangle,
\end{aligned}\\
&\begin{aligned}[t]
&\mathcal E_{\mathrm{TT}}=\langle11|\mathsf K_{\mathrm{TT}}|00\rangle,
\end{aligned}\\
&\begin{aligned}[t]
&\gamma_{\mathrm{cross}}=\langle11|\Gamma_{\mathrm{TT}}|00\rangle .
\end{aligned}
\end{aligned}
\end{equation*}

The local gains $\nu_A$ and $\nu_B$ are the probabilities that a single graviton emission flips
particle $A$ or $B$ while keeping it in the selected modes. The double-flip amplitudes $\mathcal
E_C$ and $\mathcal E_{\mathrm{TT}}$ receive contributions only from the mutual parts of the
constraint and TT exchange operators, and $\gamma_{\mathrm{cross}}$ only from the cross-species
terms $L_A^\dagger\otimes L_B+L_A\otimes L_B^\dagger$ of the emission loss. Their detailed
expressions are obtained in Appendix~\ref{app:matrix-elements}. With $c=-i\mathcal E-\tfrac12\gamma_{\mathrm{cross}}$,
diagonalizing Eq.~(\ref{eq:leading-entanglement-block}) gives the eigenvalues $\lambda_\pm$ and
$\lambda_0$ of the leading partial-transpose block and the following expression for the leading negativity:

\begin{equation}
\label{eq:leading-negativity}
\begin{aligned}
&\begin{aligned}[t]
\lambda_\pm&=\frac{\nu_A+\nu_B}{2}
\pm\sqrt{\frac{(\nu_A-\nu_B)^2}{4}+|c|^2},\quad \lambda_0=0,
\end{aligned}\\
&\begin{aligned}[t]
\mathcal N(\rho_{\mathrm{det}})&=\frac12\left[\sqrt{(\nu_A-\nu_B)^2+4|c|^2}-(\nu_A+\nu_B)\right]_+,
\end{aligned}
\end{aligned}
\end{equation}

\noindent where $[x]_+=\max(x,0)$. Since $\lambda_+\lambda_-=\nu_A\nu_B-|c|^2$ and
$\lambda_++\lambda_-=\nu_A+\nu_B\ge0$, the selected state is entangled if and only
if $|c|^2>\nu_A\nu_B$. This condition reflects the competition between local graviton gains and coherent
exchange.

As a benchmark, we evaluate the negativity for two nonrelativistic particles with the following
parameters,

\begin{equation}
\label{eq:benchmark-parameters}
\begin{aligned}
&\begin{aligned}[t]
&L=2,\quad b=1,\quad d_A=d_B=0.8,
\end{aligned}\\
&\begin{aligned}[t]
&T=t_f=100,\quad m_A=m_B=5000,
\end{aligned}\\
&\begin{aligned}[t]
&g=10^{-4},\quad\ell_A=\ell_B=0.1,
\end{aligned}
\end{aligned}
\end{equation}

\noindent in units with $\hbar=c=1$ and an arbitrary unit of length, with masses in inverse-length
units and $g=Gm_Am_B$. The nominal speed is $v\simeq0.0204$, with central momenta $\mathbf
p_{A,\pm}=(100,\mp20,0)$ and $\mathbf p_{B,\pm}=(-100,\mp20,0)$. The nonrelativistic packet width is
$\sigma_x(T)\simeq 0.14$, much smaller than the closest center separation of the two particles,
$r_{\min}\simeq0.98$; the raw branch overlap of Eq.~(\ref{eq:branch-overlap}) is
$S_\alpha\simeq1.125\times10^{-7}$; and the gravitational displacement accumulated over the flight
is bounded by $\Delta x_{\mathrm{grav}}\lesssim
G(m_A+m_B)T^2/r_{\min}^2\simeq4.2\times10^{-4}\ll\ell_\alpha$, and the deflection momentum is
bounded by $\Delta p_{\mathrm{grav}}\lesssim gT/r_{\min}^2\simeq0.01\ll1/\ell_\alpha$, so the
free-flight histories are an accurate zeroth-order geometry.

\begin{table}[tb]
\centering\small
\caption{Leading partial-transpose eigenvalue, its contributions, and the selection probability for
the benchmark of Eq.~(\ref{eq:benchmark-parameters}).}
\label{tab:benchmark}
\begin{tabularx}{\columnwidth}{@{}Y r@{}}
\toprule
Calculation or contribution & Value \\
\midrule
Newtonian prediction $-\Theta_N$ [Eq.~(\ref{eq:phase-decomposition})] & $-5.460\times10^{-6}$ \\
Full constraint interaction & $-5.158\times10^{-6}$ \\
Full conditional eigenvalue $\lambda_-$ & $-5.158\times10^{-6}$ \\
Selection probability $p_{\mathrm{sel}}$ & $1-7.628\times10^{-11}$ \\
\bottomrule
\end{tabularx}
\end{table}

Table~\ref{tab:benchmark} compares the Newtonian branch-phase prediction with the full
field-theoretic calculation (see Appendix~\ref{app:matrix-elements} for numerical details). The entries of the block
in Eq.~(\ref{eq:leading-entanglement-block}) are $\mathcal E_C+\mathcal
E_{\mathrm{TT}}\simeq-5.16\times10^{-6}$, $\nu_A\simeq\nu_B\simeq6.5\times10^{-12}$,
and $\gamma_{\mathrm{cross}}\simeq-6.68\times10^{-12}$. The
eigenvalues of $\mathsf D$ are $(-5.158\times10^{-6},\ 0,\ +5.158\times10^{-6})$, giving the
leading negativity

\begin{equation*}
\mathcal N(\rho_{\mathrm{det}})=5.158\times10^{-6}.
\end{equation*}

The constraint interaction accounts for almost all of the entanglement. The magnitude of its
negative eigenvalue lies about $5.5\%$ below the Newtonian branch-phase prediction
$|\Theta_N|=5.460\times10^{-6}$. This relatively large correction, despite the small particle
velocities, arises primarily from the current--current coupling in Eq.~(\ref{eq:constraint-kernel}).
The product of the transverse velocities $v_A^y v_B^y$ changes sign upon reversing either branch
label, so the corresponding contributions add in the signed branch sum of
Eq.~(\ref{eq:phase-decomposition}). The resulting correction to the entangling phase is of order
$-(d/T)^2\phi_0$, where the common phase $\phi_0$ is much larger than $|\Theta_N|$. The total
graviton emission probability is
$\operatorname{Tr}(\Gamma_{\mathrm{TT}}\rho_0)=2.112\times10^{-10}$, of which $1.349\times10^{-10}$
remains within the selected modes and $7.628\times10^{-11}$ recoils outside them, so
Eq.~(\ref{eq:selection-probability}) gives $p_{\mathrm{sel}}=1-7.628\times10^{-11}$. In this
example, the contributions from Hermitian TT exchange and TT dissipation are negligible. They shift
the eigenvalue by relative amounts of order $10^{-5}$ and $10^{-6}$, respectively.

\subsection{\texorpdfstring{TT-sector entanglement at a stationary constraint zero}{TT-sector
entanglement at a stationary constraint zero}}

From Sec.~III we know that $\mathcal E_C$ and $\mathcal E_{\mathrm{TT}}$ are separately proper-gauge invariant,
and therefore it is worth exploring the possibility of a zero of the constraint amplitude $\mathcal E_C=0$.
In this case, with the general-relativistic constraint interaction held fixed, any model treating the TT modes classically
predicts no leading-order entanglement, whereas perturbative quantum gravity can predict
genuine entanglement driven entirely by the quantized TT modes. This cancellation is
possible because the velocity-dependent couplings reduce the entangling
phase, as the previous example shows (see also Ref.~\cite{toros} for a related
cancellation in trapped oscillators). At fixed $L$, $b$, and $d_\alpha$, the ratio of the
Newtonian phase $\Theta_N$ to the common phase $\phi_0$ [Eq.~(\ref{eq:phase-decomposition})] does not depend on the flight time $T$,
while the current--current contribution relative to $\phi_0$ grows as $(d/T)^2$, and one can
look for a zero of the constraint amplitude at shorter flight times.

For a general product input $|\psi\rangle=|\psi_A,\psi_B\rangle$ and the orthogonal product state
$|\chi\rangle=|\psi_A^\perp,\psi_B^\perp\rangle$, the full selected constraint amplitude $\mathcal
E_C=\langle\chi|P_{\mathrm{sel}}\mathsf K_CP_{\mathrm{sel}}|\psi\rangle$ is in general complex,
and requiring it to vanish therefore imposes two separate real conditions,
which complicates the search for a zero. To simplify the problem, we exploit the freedom to choose
the initial relative phase between the two branches of each particle. In particular, if a symmetry
of the constraint interaction interchanges the initial product state \(|\psi\rangle\) and the orthogonal
product state \(|\chi\rangle\) up to a common sign, Hermiticity implies that the entangling
amplitude \(\mathcal E_C\) is real. The search for a constraint zero then reduces to satisfying a single real condition.
Such a symmetry arises naturally in our free-flight configuration when the two particles have equal masses,
wavepacket widths, and arm lengths. Consider the operation \(U_{\mathrm{IX}}\) defined by spatial
inversion \(\mathbf x\to-\mathbf x\) followed by exchange of the two species.
As can be seen from Eq.~(\ref{eq:branch-trajectories}), spatial inversion maps the initial position and momentum of branch \(s\) of
particle \(A\) onto those of branch \(-s\) of particle \(B\), and vice versa. The combined inversion–exchange
operation therefore preserves the free evolution, the constraint interaction, and the TT-vacuum channel.
On the selected two-mode space it acts as a branch flip on each particle
followed by a SWAP. In the basis $(++,+-,-+,--)$, we have\looseness=-1

\begin{align*}
&U_{\mathrm{IX}}=\operatorname{SWAP}(X\otimes X),\qquad
U_{\mathrm{IX}}^\dagger=U_{\mathrm{IX}},\qquad U_{\mathrm{IX}}^2=I,\\
&U_{\mathrm{IX}}|{+}{+}\rangle=|{-}{-}\rangle,\qquad
U_{\mathrm{IX}}|{+}{-}\rangle=|{+}{-}\rangle,\qquad
U_{\mathrm{IX}}|{-}{+}\rangle=|{-}{+}\rangle,\\
&\big[U_{\mathrm{IX}},\,P_{\mathrm{sel}}\mathsf K_C P_{\mathrm{sel}}\big]=0.
\end{align*}

For the initial preparation considered in the preceding example, each local state is an eigenstate
of the branch-flip operator \(X\). Introducing a relative phase of \(\pi/2\) between the two branches
instead ensures that \(X\) maps each local state onto its orthogonal complement up to a phase:
\begin{equation*}
\begin{aligned}
&\begin{aligned}[t]
&|\psi_\alpha\rangle=\frac{c_{\alpha+}^\dagger+i\,c_{\alpha-}^\dagger}{\sqrt2}|0_\alpha\rangle,
\end{aligned}\\
&\begin{aligned}[t]
&|\psi_\alpha^\perp\rangle=\frac{c_{\alpha+}^\dagger-i\,c_{\alpha-}^\dagger}{\sqrt2}|0_\alpha\rangle,
\end{aligned}
\end{aligned}
\end{equation*}
with $U_{\mathrm{IX}}|\psi\rangle=-|\chi\rangle$, which forces $\mathcal E_C$ and
$\mathcal E_{\mathrm{TT}}$ to be strictly real. We can then solve for a \textbf{stationary zero} of
$\mathcal E_C(L,T)$ with the same values of $b$, $d$, $m$, and $\ell$ as in
Eq.~(\ref{eq:benchmark-parameters}) along the free-flight family $\mathbf p_{\alpha
s}=m_\alpha\mathbf v_{\alpha s}(L,T)$ of Eq.~(\ref{eq:branch-trajectories}):

\begin{equation}
\label{eq:stationary-constraint-zero}
\mathcal E_C(L_\dagger,T_\dagger)=0,\qquad
\left.\partial_L\mathcal E_C(L,T)\right|_{(L_\dagger,T_\dagger)}=0,
\end{equation}

\noindent so that coordinated variations of $L$, with the momenta adjusted according to
Eq.~(\ref{eq:branch-trajectories}), enter $\mathcal E_C$ only quadratically.

At this stationary zero, in the input-adapted local basis $|0\rangle_\alpha=|\psi_\alpha\rangle$,
$|1\rangle_\alpha=|\psi_\alpha^\perp\rangle$, the leading partial-transpose block reduces to the TT
sector:

\begin{equation}
\label{eq:tt-entanglement-block}
\begin{aligned}
&\begin{aligned}[t]
\mathsf D_{\mathrm{TT}}
&=\begin{pmatrix}
\nu_B&-\gamma_{\mathrm{cross}}/2+i\mathcal E_{\mathrm{TT}}&0\\
-\gamma_{\mathrm{cross}}/2-i\mathcal E_{\mathrm{TT}}&\nu_A&0\\
0&0&0
\end{pmatrix},
\end{aligned}\\
&\begin{aligned}[t]
\lambda_-^{\mathrm{TT}}
&=\frac{\nu_A+\nu_B}{2}
-\sqrt{\frac{(\nu_A-\nu_B)^2}{4}
+\mathcal E_{\mathrm{TT}}^2+\frac{\gamma_{\mathrm{cross}}^2}{4}}.
\end{aligned}
\end{aligned}
\end{equation}

\begin{table}[tb]
\centering\small
\caption{Leading-order channel data at the stationary constraint zero of
Eq.~(\ref{eq:stationary-constraint-zero}) for the phase-shifted symmetric input ($b=1$, $d=0.8$,
$m=5000$, $\ell=0.1$, $g=10^{-4}$).}
\label{tab:stationary-zero}
\begin{tabularx}{\columnwidth}{@{}Y r@{}}
\toprule
Quantity & Stationary zero \\
\midrule
$L_\dagger$ & $2.397595$ \\
$T_\dagger=t_f$ & $22.503646$ \\
$\mathcal E_{\mathrm{TT}}$ & $7.918\times10^{-9}$ \\
$\nu_A,\ \nu_B$ & $3.653\times10^{-9}$ \\
$\gamma_{\mathrm{cross}}$ & $-2.570\times10^{-9}$ \\
Conditional $\lambda_-^{\mathrm{TT}}$ & $-4.368\times10^{-9}$ \\
$1-p_{\mathrm{sel}}$ through order $G$ & $5.537\times10^{-8}$ \\
\bottomrule
\end{tabularx}
\end{table}

Table~\ref{tab:stationary-zero} presents the channel data at the numerical solution of
Eq.~(\ref{eq:stationary-constraint-zero}), with $L_\dagger$ and $T_\dagger$ rounded for display. The
partial transpose of the conditional state has a negative eigenvalue
$\lambda_-^{\mathrm{TT}}=-4.368\times10^{-9}$, giving a leading negativity of $4.368\times10^{-9}$.
We note that this entanglement requires Hermitian TT exchange. Setting $\mathcal E_{\mathrm{TT}}=0$
in Eq.~(\ref{eq:tt-entanglement-block}) leaves two strictly positive eigenvalues and one zero
eigenvalue. The entanglement generated by virtual TT exchange therefore survives the competing
effects of finite-time graviton emission and loss.

\section{\texorpdfstring{Discussion and conclusions}{Discussion and conclusions}}

By treating both massive particles and linearized general relativity field-theoretically within the
low-energy EFT, we have obtained an explicit, proper-gauge-invariant account of gravitationally
induced entanglement in free flight to leading order. Working directly from the ADM Hamiltonian in the
reference gauge yields the full relativistic instantaneous
constraint interaction $H_C$, which reduces to the Newtonian potential in the Newtonian limit, alongside
the radiative TT coupling $H_{\mathrm{TT}}$ from a single
canonical reduction. The Dyson expansion then yields the finite-time matter channel and
mode-selection probability through order $G$ for orthonormal outgoing Gaussian modes.

Our analysis confirms that the gravitational constraints alone can generate entanglement, even
though they carry no independent dynamical degrees of freedom. The separate proper-gauge invariance
of the constraint and TT contributions to the entangling amplitude gives physical meaning to this
distinction and allows us to investigate under what circumstances the quantization of the radiative
sector becomes essential. In particular, we identify a stationary-zero configuration in which the
constraint contribution vanishes at leading order, yet the two particles remain entangled through
virtual graviton exchange. A model retaining the same constraint interaction but treating the TT
sector as a classical mean field would predict no entanglement at this order.

A natural extension of this work is to investigate how our conclusions depend on the initial state
of the radiative sector, for instance by replacing the TT vacuum with a thermal state. Of particular
interest is whether a similar separation of the constraint and radiative contributions can be
achieved in an experimentally realistic setting. While the present free-flight configuration
provides a theoretical demonstration of this possibility, its experimental realization poses
significant challenges. It would be interesting to explore whether alternative interferometric
geometries or externally controlled trajectories could suppress the constraint contribution while
retaining an experimentally detectable entanglement signal from virtual graviton exchange.

\clearpage
\onecolumngrid
\begin{acknowledgments}
We thank Hang Qi for helpful discussions.
\end{acknowledgments}

\section*{AI Use Disclosure}

Assistance with analytical derivations and numerical calculations was
provided by OpenAI's GPT models, and Anthropic's Claude Opus 5.5. The author
directed the research and takes full responsibility for the results.

\appendix
\renewcommand{\theequation}{\thesection.\arabic{equation}}
\renewcommand{\thesubsection}{\arabic{subsection}}

\section{\texorpdfstring{Symplectic geometry, presymplectic reduction, and surface
charges}{Symplectic geometry, presymplectic reduction, and surface charges}}
\label{app:symplectic}

This appendix summarizes the symplectic framework underlying Secs. III A and III B, using a
momentum-first convention throughout. For a more detailed introduction to the symplectic
formulation of Hamiltonian mechanics and its application to gravitational surface charges,
we refer the reader to Ref.~\cite{ref16}.

\subsection{\texorpdfstring{Symplectic manifolds, Hamiltonian flows, and Poisson
brackets}{Symplectic manifolds, Hamiltonian flows, and Poisson brackets}}

Let $(\mathcal M,\omega)$ be a smooth phase space equipped with a closed ($d\omega=0$),
nondegenerate 2-form $\omega$. In Darboux canonical coordinates $(q^i,p_i)$, the canonical 1-form
$\Theta$ and symplectic form are

\begin{equation}
\label{eq:canonical-symplectic-form}
\Theta=\sum_i p_i\,dq^i,\qquad
\omega=d\Theta=\sum_i dp_i\wedge dq^i.
\end{equation}

Nondegeneracy associates to every smooth function $f\in C^\infty(\mathcal M)$ a unique
\textbf{Hamiltonian vector field} $X_f$ defined by contracting $X_f$ into the first slot of
$\omega$:

\begin{equation}
\label{eq:hamiltonian-vector-field}
\iota_{X_f}\omega=-df
\quad\Longleftrightarrow\quad
\omega(X_f,v)=-df(v)\quad\forall\,v\in T\mathcal M.
\end{equation}

In canonical coordinates, $X_f=\sum_i\left(\frac{\partial f}{\partial p_i}\frac{\partial}{\partial
q^i}-\frac{\partial f}{\partial q^i}\frac{\partial}{\partial p_i}\right)$. A flow generated by $X_f$
preserves $\omega$ since Cartan's formula gives $\mathcal
L_{X_f}\omega=d(\iota_{X_f}\omega)+\iota_{X_f}(d\omega)=-d^2f=0$. The Poisson bracket of two
functions is

\begin{equation*}
\{f,g\}\equiv\omega(X_g,X_f)=df(X_g)=X_g(f),
\end{equation*}

\noindent which gives $\{q^i,p_j\}=\delta^i_j$ and $\delta_g f\equiv X_g(f)=\{f,g\}$.

\subsection{\texorpdfstring{Presymplectic form and first-class vs. second-class
constraints}{Presymplectic form and first-class vs. second-class constraints}}

Suppose a regular constraint submanifold $\mathcal C\subset\mathcal M$ is defined as the common zero
set $\Phi_A(z)=0$ ($A=1,\ldots,K$) with linearly independent differentials $d\Phi_A$. A tangent
vector $v\in T_z\mathcal C$ satisfies $d\Phi_A(v)=0$ for every $A$. Pulling back $\omega$ along the
inclusion $i:\mathcal C\hookrightarrow\mathcal M$ yields the \textbf{presymplectic form}
$\omega_{\mathcal C}=i^*\omega$, which is always closed ($d\omega_{\mathcal C}=0$) but generally
degenerate, with kernel

\begin{equation}
\label{eq:presymplectic-kernel}
\ker(\omega_{\mathcal C})_z=\{v\in T_z\mathcal C\mid \omega(v,w)=0\ \ \forall\,w\in T_z\mathcal C\}.
\end{equation}

If all constraints are \textbf{first class} ($\{\Phi_A,\Phi_B\}|_{\mathcal C}=0$), then
$d\Phi_B(X_{\Phi_A})=\{\Phi_B,\Phi_A\}=0$ on $\mathcal C$, so every $X_{\Phi_A}$ is tangent to
$\mathcal C$. Moreover, for any $w\in T_z\mathcal C$, Eq.~(\ref{eq:hamiltonian-vector-field}) gives

\begin{equation}
\label{eq:first-class-null-directions}
\omega_{\mathcal C}(X_{\Phi_A},w)=-d\Phi_A(w)=0
\quad\Longrightarrow\quad
X_{\Phi_A}\in\ker(\omega_{\mathcal C})_z.
\end{equation}

Since the differentials $d\Phi_A$ span the conormal space of $\mathcal C$, the Hamiltonian vectors
$X_{\Phi_A}$ of Eq.~(\ref{eq:first-class-null-directions}) span the entire kernel
$\ker(\omega_{\mathcal C})$. Because $\omega_{\mathcal C}$ is closed, $\ker(\omega_{\mathcal C})$ is
involutive and integrates by Frobenius' theorem into gauge orbits $\mathcal O_z$; quotienting
$\Gamma_{\mathrm{phys}}=\mathcal C/\!\sim$ removes the kernel and induces a nondegenerate reduced
symplectic form $\omega_{\mathrm{phys}}$ with $\pi^*\omega_{\mathrm{phys}}=\omega_{\mathcal C}$. By
contrast, if the constraints are \textbf{second class} ($\det\{\Phi_A,\Phi_B\}\neq0$), no nonzero
linear combination of $X_{\Phi_A}$ is tangent to $\mathcal C$, so $\ker(\omega_{\mathcal C})=\{0\}$
and $(\mathcal C,\omega_{\mathcal C})$ is itself symplectic, with brackets given by the Dirac
bracket.

\subsection{\texorpdfstring{Spatial boundaries and gravitational surface charges}{Spatial boundaries
and gravitational surface charges}}

In ADM field theory on a spatial slice $\Sigma$ with asymptotic boundary conditions, the canonical
1-form is $\Theta=\int_\Sigma d^3x\,(\pi^{ij}d\gamma_{ij}+\sum_\alpha\Pi_\alpha d\phi_\alpha)$ and
$\Omega_\Sigma=d\Theta$. Given a known infinitesimal symmetry flow $X_\alpha$ preserving the
boundary class, finding its Hamiltonian generator $G_\alpha$ is the inverse problem of
Eq.~(\ref{eq:hamiltonian-vector-field}):

\begin{equation*}
dG_\alpha(v)=-\Omega_\Sigma(X_\alpha,v)=\Omega_\Sigma(v,X_\alpha)
\qquad\text{for every admissible variation }v.
\end{equation*}

As an explicit example, consider a spatial diffeomorphism generated by a smooth vector field $\xi^i$
approaching a constant asymptotic translation. Its action on Cauchy data
$(\gamma_{ij},\pi^{ij},\phi_\alpha,\Pi_\alpha)$ is the cotangent lift of the configuration pullback
$Y_\xi=(\mathcal L_\xi\gamma,\mathcal L_\xi\phi)$, which preserves $\Theta$ ($\mathcal
L_{X_\xi}\Theta=0$). Cartan's formula
$0=\iota_{X_\xi}d\Theta+d(\iota_{X_\xi}\Theta)=\iota_{X_\xi}\Omega_\Sigma+d(\Theta(X_\xi))$ directly
gives the generator

\begin{equation}
\label{eq:spatial-diffeomorphism-generator}
G_\xi=\Theta(X_\xi)=\int_\Sigma d^3x\,\left(\pi^{ij}\mathcal
L_\xi\gamma_{ij}+\sum_\alpha\Pi_\alpha\mathcal L_\xi\phi_\alpha\right).
\end{equation}

Varying $G_\xi$ of Eq.~(\ref{eq:spatial-diffeomorphism-generator}) under any admissible variation
$v=(v_\gamma,v_\pi,v_\phi,v_\Pi)$ satisfying Eq.~(\ref{eq:asymptotic-falloffs-and-parity}) yields

\begin{equation*}
dG_\xi(v)+\Omega_\Sigma(X_\xi,v)
=\lim_{r\to\infty}\oint_{S_r}\xi^k\left(\pi^{ij}v_{\gamma\,ij}+\sum_\alpha\Pi_\alpha
v_{\phi_\alpha}\right)dS_k=0,
\end{equation*}

\noindent because $\xi^k=O(1)$, $\pi^{ij}=O(r^{-2})$, and $v_{\gamma\,ij}=O(r^{-1})$ make the
integrand $O(r^{-3})$ on a sphere of area $O(r^2)$. Integrating $\pi^{ij}\mathcal
L_\xi\gamma_{ij}=2\pi^{ij}D_i\xi_j=2\partial_i(\pi^{ij}\xi_j)-2\xi_jD_i\pi^{ij}$ by parts and noting
that $\sum_\alpha\Pi_\alpha\partial_i\phi_\alpha=-\sqrt\gamma\,j_i$ for minimally coupled scalar
fields (matching Eq.~(\ref{eq:adm-hamiltonian})) expresses this same generator in terms of the
momentum constraint $\mathcal H_i$ plus a finite surface charge:

\begin{equation}
\label{eq:momentum-surface-charge}
G_\xi=\int_\Sigma d^3x\,\xi^i\mathcal H_i+Q_{\partial,\xi},
\qquad
Q_{\partial,\xi}=2\lim_{r\to\infty}\oint_{S_r}\pi^{ij}\xi_j\,dS_i.
\end{equation}

Omitting the charge in Eq.~(\ref{eq:momentum-surface-charge}) leaves an uncanceled surface variation
$-dQ_{\partial,\xi}(v)$. For a spatial translation at infinity, $Q_{\partial,\xi}$ measures the
corresponding component of the ADM momentum. The analogous boundary term for a normal deformation
comes from varying the spatial curvature in Eq.~(\ref{eq:adm-hamiltonian}) \cite{ref13,ref16}.
An asymptotic time translation ($\epsilon^0\to1$, $\epsilon^i\to0$) thus carries the ADM energy
of Eq.~(\ref{eq:adm-energy}) as its charge.

For the $O(r^{-1})$ deformations of Sec. III B, the falloffs in
Eq.~(\ref{eq:asymptotic-falloffs-and-parity}) \cite{ref13,ref39} make the surface integrands
$O(r^{-3})$, since the leading terms scale as $\epsilon_j v_\pi^{ij}$,
$\epsilon^0\partial v_\gamma$, and $(\partial\epsilon^0)v_\gamma$.
The integrals over $S_r$ therefore vanish as $r^{-1}$, so these deformations are proper gauge
transformations by Eq.~(\ref{eq:presymplectic-charge-criterion}).

\section{Reduced ADM Hamiltonian}
\label{app:reduced-adm}

We derive Eq.~(\ref{eq:reduced-hamiltonian}) by expanding the ADM Hamiltonian and then
substituting the solutions of the linearized constraints found in Sec. III A. This direct
substitution is possible because the matter and TT variables retain their canonical brackets
on the reference section $Q_a=0$ [Eq.~(\ref{eq:gravitational-symplectic-form})].

We first separate the unit part of the lapse from its perturbation. With $N\to1$ and $N^i\to0$
at spatial infinity, Eq.~(\ref{eq:adm-hamiltonian}) reads
\begin{equation}
\label{eq:adm-lapse-split}
H_c[N,N^i]=H_c[1,0]+\int d^3x\left(N^{(1)}\mathcal H+N^i\mathcal H_i\right),
\qquad H_c[1,0]=\int d^3x\,\mathcal H+H_\partial .
\end{equation}
This split entails no further gauge choice.

Since the lapse perturbation $N^{(1)}$ and the shift $N^i$ are themselves of first order in the
gravitational perturbations, their products with the linear gravitational parts of the constraints
are already of quadratic order. Likewise, their products with the flat-background matter sources
are already of linear order in the gravitational coupling to matter. Higher-order corrections to
either contribution therefore lie beyond the truncation adopted in Sec.~III A.

Recall that, to linear order, the spatial Ricci scalar is $\kappa_g P_0$ and the gravitational part
of the momentum constraint is $-2\partial_jp_{ij}/\kappa_g=P_i/\kappa_g$
[Eq.~(\ref{eq:gauge-canonical-pairs})]. The second term in Eq.~(\ref{eq:adm-lapse-split}) thus
reduces to
\begin{equation}
\label{eq:multiplier-cancellation}
\int d^3x\left[
N^{(1)}\left(\varepsilon-\frac{2P_0}{\kappa_g}\right)
+N_i\left(\frac{P_i}{\kappa_g}-j_i\right)\right]=0,
\end{equation}
where the equality to zero follows from Eq.~(\ref{eq:linearized-constraints}). Thus the lapse and shift found in
Eq.~(\ref{eq:constraint-and-multiplier-solutions}) preserve the gauge during evolution, but
their explicit values drop out of the reduced Hamiltonian.

The unit lapse in $H_c[1,0]$ requires us to expand $\mathcal H$ one order further, keeping
the quadratic gravitational energy and the linear coupling to matter. We write this part of the Hamiltonian as
\begin{equation}
\label{eq:adm-hamiltonian-split}
H_c[1,0]=
\underbrace{\int d^3x\,\sqrt\gamma\,\varepsilon}_{H_m}
+\underbrace{\int d^3x\,\frac{16\pi G}{\sqrt\gamma}
\left(\pi_{ij}\pi^{ij}-\frac12\pi^2\right)}_{H_{\mathrm{kin}}}
+\underbrace{H_\partial-\frac{1}{16\pi G}\int d^3x\,\sqrt\gamma\,{}^{(3)}R}_{H_R},
\end{equation}
and evaluate each term using the decomposition of Sec. III A,
\begin{equation}
\label{eq:reference-data-reduction}
h_{ij}=h_{ij}^{\mathrm{TT}}+\frac{2\psi}{\kappa_g}\delta_{ij},
\qquad p_{ij}=p_{ij}^{\mathrm{TT}}-\frac{2}{\kappa_g}(\mathbb LW)_{ij}.
\end{equation}
In each case we separate the independent TT modes from the constrained fields $\psi$ and $W_i$.

In the matter energy $H_m$, both $\sqrt\gamma$ and $\varepsilon$ depend on the spatial metric.
To vary their product at fixed $(\phi_\alpha,\Pi_\alpha)$, we use
$H_m=\sum_\alpha\int d^3x\,\Pi_\alpha\dot\phi_\alpha-L_m$. The induced variations of
$\dot\phi_\alpha$ cancel because $\Pi_\alpha=\delta L_m/\delta\dot\phi_\alpha$, leaving
$\delta_\gamma H_m|_{\phi,\Pi}=-\delta_\gamma L_m|_{\phi,\dot\phi}$ \cite{ref52}.
By the definition of the spatial stress, the linear change about flat space is therefore
\begin{equation}
\label{eq:linear-matter-coupling}
H_m^{(1)}=-\frac{\kappa_g}{2}\int d^3x\,h_{ij}\mathsf T^{ij}
=-\frac{\kappa_g}{2}\int d^3x\,h_{ij}^{\mathrm{TT}}\mathsf T^{ij}
-\int d^3x\,\psi S .
\end{equation}

The kinetic energy $H_{\mathrm{kin}}$ is already quadratic in the momentum, so we may evaluate
its metric coefficients at $\gamma_{ij}=\delta_{ij}$. Maximal slicing gives $p_{ii}=0$ at
linear order. Moreover, $\int d^3x\,p_{ij}^{\mathrm{TT}}(\mathbb LW)_{ij}
=-2\int d^3x\,W_j\partial_i p_{ij}^{\mathrm{TT}}=0$ by tracelessness and transversality.
With $p^{ij}=\kappa_g\pi^{ij}$ and $\kappa_g^2=32\pi G$, we obtain
\begin{equation}
\label{eq:momentum-decomposition}
H_{\mathrm{kin}}^{(2)}=\frac12\int d^3x\,p_{ij}p_{ij}
=\frac12\int d^3x\,p_{ij}^{\mathrm{TT}}p_{ij}^{\mathrm{TT}}
+\frac{1}{16\pi G}\int d^3x\,(\mathbb LW)_{ij}(\mathbb LW)_{ij}.
\end{equation}

Finally, consider the spatial curvature and ADM surface contributions to $H_R$. Since the
background spatial curvature vanishes, the linear contribution to the curvature density is
\begin{equation*}
\left(\sqrt{\gamma}\,{}^{(3)}R\right)^{(1)}
=\kappa_g P_0
=\kappa_g\partial_i\left(\partial_j h_{ij}-\partial_i h_{jj}\right).
\end{equation*}
Applying the divergence theorem and using $\kappa_g^2=32\pi G$, we obtain
\begin{equation*}
\begin{aligned}
H_R^{(1)}
&=H_\partial^{(1)}-\frac{2}{\kappa_g}\int_\Sigma d^3x\,P_0\\
&=H_\partial^{(1)}-\frac{2}{\kappa_g}\lim_{r\to\infty}
\oint_{S_r}(\partial_j h_{ij}-\partial_i h_{jj})\,dS_i\\
&=0,
\end{aligned}
\end{equation*}
where the last equality follows directly from substituting $\gamma_{ij}=\delta_{ij}+\kappa_g h_{ij}$
into the ADM surface term of Eq.~(\ref{eq:adm-energy}).

At quadratic order, the surface terms scale as $r^2 h\,\partial h=O(r^{-1})$ and vanish.
Integrating the derivatives of the connection by parts leaves products of the linearized
connections $\kappa_g A^k{}_{ij}$, where
$A^k{}_{ij}=\tfrac12(\partial_i h_{jk}+\partial_j h_{ik}-\partial_k h_{ij})$.
Writing $h=h_{ii}$ and $d_i=\partial_j h_{ij}$, we obtain
\begin{equation}
\label{eq:quadratic-curvature-energy}
\begin{aligned}
H_R^{(2)}&=-2\int d^3x\,\delta^{ij}
\left(A^k{}_{i\ell}A^\ell{}_{jk}-A^k{}_{ij}A^\ell{}_{k\ell}\right)\\
&=\int d^3x\left[\frac12(\partial_k h_{ij})^2-d_i d_i
+d_i\partial_i h-\frac12(\partial_i h)^2\right],
\end{aligned}
\end{equation}
where we used $\int d^3x\,(\partial_k h_{ij})(\partial_i h_{kj})=\int d^3x\,d_jd_j$.
For the TT part only the first term in the second line survives. For the scalar part $h_{ij}=f\delta_{ij}$,
with $f=2\psi/\kappa_g$, we have $h=3f$ and $d_i=\partial_i f$. The four terms then give
$(\tfrac32-1+3-\tfrac92)(\nabla f)^2=-(\nabla f)^2$. The mixed terms vanish by the TT
conditions, so
\begin{equation}
\label{eq:reference-curvature-energy}
H_R^{(2)}=\frac12\int d^3x\,(\partial_k h_{ij}^{\mathrm{TT}})^2
-\frac{1}{8\pi G}\int d^3x\,(\nabla\psi)^2 .
\end{equation}

Adding the TT terms in Eqs.~(\ref{eq:momentum-decomposition}) and
(\ref{eq:reference-curvature-energy}) gives the free TT Hamiltonian. Its coupling to matter
comes from Eq.~(\ref{eq:linear-matter-coupling}). The remaining terms in these three equations
give the instantaneous interaction, so that
\begin{equation}
\label{eq:reduced-adm-assembled}
\begin{aligned}
H_{\mathrm{red}}&=H_m^{(0)}+H_{\mathrm{TT}}^{(0)}+H_{\mathrm{TT}}+H_C,\\
H_C&=\int d^3x\left[
-\psi S
+\frac{(\mathbb LW)_{ij}(\mathbb LW)_{ij}}{16\pi G}
-\frac{(\nabla\psi)^2}{8\pi G}\right].
\end{aligned}
\end{equation}
This completes the derivation of Eq.~(\ref{eq:reduced-hamiltonian}).

To express $H_C$ entirely in terms of the sources, we integrate by parts and use the scalar
and momentum constraints,
\begin{equation*}
\begin{aligned}
\int d^3x\,(\nabla\psi)^2&=-\int d^3x\,\psi\nabla^2\psi
=4\pi G\int d^3x\,\psi\varepsilon,\\
\int d^3x\,(\mathbb LW)_{ij}(\mathbb LW)_{ij}
&=-2\int d^3x\,W_j\partial_i(\mathbb LW)_{ij}=-16\pi G\int d^3x\,W_j j_j .
\end{aligned}
\end{equation*}
The curvature term thus contributes $-\tfrac12\int d^3x\,\psi\varepsilon$. Combining it with
the stress and current terms gives
\begin{equation}
\label{eq:constraint-energy-sources}
H_C=-\int d^3x\left[\psi\left(\frac{\varepsilon}{2}+S\right)+W_i j_i\right].
\end{equation}
Substituting $\psi(\mathbf k)=4\pi G\varepsilon(\mathbf k)/k^2$,
$\mathbf W_T=-8\pi G\,\mathbf j_T/k^2$, and $\mathbf W_L=-6\pi G\,\mathbf j_L/k^2$
from Eq.~(\ref{eq:constraint-and-multiplier-solutions}) and symmetrizing the stress term
under $\mathbf k\to-\mathbf k$, we recover the kernel of Eq.~(\ref{eq:constraint-kernel}).

\section{Gaussian matrix elements and numerical evaluation}
\label{app:matrix-elements}

In this appendix we derive the Newtonian branch phases, obtain the selected-mode matrix elements
entering the block in Eq.~(\ref{eq:leading-entanglement-block}), and describe their numerical evaluation.

\subsection{Newtonian dynamics and the entangling phase}

For the Newtonian prediction in Table~\ref{tab:benchmark}, we evaluate the potential of
Eq.~(\ref{eq:newtonian-limit}) along the free trajectories of Eq.~(\ref{eq:branch-trajectories}),
neglecting finite packet widths, recoil, and transitions between modes. In the interaction picture
the resulting Hamiltonian is diagonal in the joint branch basis,
\begin{equation*}
H_N(t)=-\sum_{s_A,s_B}\frac{g}{r_{s_As_B}(t)}|s_As_B\rangle\langle s_As_B|,
\qquad
r_{s_As_B}^2(t)=4L^2u^2+\left[b+\frac{u}{2}(s_Ad_A-s_Bd_B)\right]^2,
\end{equation*}
where $u=1-t/T$. Since the branch projectors are time independent, the evolution
$U_N(T)=e^{-i\mathsf K_N}$ assigns a phase $e^{i\Phi_{s_As_B}}$ to each branch, with
\begin{equation}
\label{eq:newtonian-branch-phase}
\mathsf K_N=\int_0^T dt\,H_N(t)
=-\sum_{s_A,s_B}\Phi_{s_As_B}|s_As_B\rangle\langle s_As_B|,
\qquad
\Phi_{s_As_B}=g\int_0^T\frac{dt}{r_{s_As_B}(t)}.
\end{equation}

Using $|s\rangle_\alpha\langle s|=(I_\alpha+sZ_\alpha)/2$ from Eq.~(\ref{eq:mode-pauli-operators}),
we decompose $\mathsf K_N$ into terms that generate a common phase, two local rotations, and an
entangling phase,
\begin{equation}
\label{eq:phase-decomposition}
\begin{aligned}
-\mathsf K_N&=\phi_0 I+\phi_A^{\mathrm{loc}}Z_A+\phi_B^{\mathrm{loc}}Z_B+\Theta_N Z_A Z_B,\\
\Theta_N&=\tfrac14\left(\Phi_{++}-\Phi_{+-}-\Phi_{-+}+\Phi_{--}\right),
\end{aligned}
\end{equation}
where $\phi_0=\tfrac14\sum_{s_A,s_B}\Phi_{s_As_B}$ and
$\phi_\alpha^{\mathrm{loc}}=\tfrac14\sum_{s_A,s_B}s_\alpha\Phi_{s_As_B}$.
At fixed geometry, the substitution $u=1-t/T$ makes each branch phase proportional to $T$,
so $\Theta_N/\phi_0$ is independent of the flight time, as used in Sec.~V B.

Up to the common phase and local rotations which do not contribute to the entanglement, the input of Eq.~(\ref{eq:initial-matter-state})
evolves to
\begin{equation}
\label{eq:entangling-phase-state}
e^{i\Theta_N Z_AZ_B}|+_x,+_x\rangle
=\cos\Theta_N\,|+_x,+_x\rangle+i\sin\Theta_N\,|-_x,-_x\rangle .
\end{equation}
The negativity is therefore $\mathcal N_N=\tfrac12|\sin 2\Theta_N|$.
In the notation of Sec.~V A, the Newtonian double-flip amplitude is
$\langle-_x,-_x|\mathsf K_N|+_x,+_x\rangle=-\Theta_N$, giving the leading
partial-transpose eigenvalue $\lambda_-^{\mathrm N}=-|\Theta_N|$.

For the benchmark of Eq.~(\ref{eq:benchmark-parameters}), integration of
Eq.~(\ref{eq:newtonian-branch-phase}) gives $\Theta_N=5.45968\times10^{-6}$ and
$\phi_0=5.23\times10^{-3}$. At the stationary zero of the full constraint amplitude
in Table~\ref{tab:stationary-zero}, the Newtonian phase remains nonzero,
$\Theta_N=1.16738\times10^{-6}$, with $\phi_0=1.06\times10^{-3}$.

\subsection{\texorpdfstring{Matrix elements between selected modes}{Matrix elements between selected
modes}}

For particle $\alpha$, let $r,s\in\{+1,-1\}$ label the final and initial selected modes,
respectively. Any Fourier stress component $O=\int_{\mathbf p}o(\mathbf p+\mathbf k,\mathbf p)\,|\mathbf p+\mathbf
k\rangle\langle\mathbf p|$ of the form in Eq.~(\ref{eq:stress-momentum-transfer}) has selected
matrix elements

\begin{equation}
\label{eq:selected-mode-matrix-element}
\langle r|O|s\rangle_\alpha=\int_{\mathbf p}w^*_{\alpha r}(\mathbf p+\mathbf k)\;o(\mathbf p+\mathbf
k,\mathbf p)\;w_{\alpha s}(\mathbf p).
\end{equation}

In a mutual transition in which $A$ receives $+\mathbf k$ and $B$ receives $-\mathbf k$, define the
recoil energies

\begin{equation}
\label{eq:recoil-energies}
\omega_A=E_{A,\mathbf p_A+\mathbf k}-E_{A,\mathbf p_A},\qquad
\omega_B=E_{B,\mathbf p_B-\mathbf k}-E_{B,\mathbf p_B}.
\end{equation}

Applying Eq.~(\ref{eq:selected-mode-matrix-element}) to both species and integrating $H_C^{AB}$ of
Eq.~(\ref{eq:constraint-interaction}) over $[0,t_f]$, with
$\int_0^{t_f}dt\,e^{i(\omega_A+\omega_B)t}=\mathcal A_{t_f}(\omega_A+\omega_B)$ and the recoil
energies of Eq.~(\ref{eq:recoil-energies}), gives the mutual constraint matrix in the selected
basis:

\begin{equation}
\label{eq:constraint-matrix-elements}
\begin{aligned}
(\mathsf K_C^{AB})_{r_A r_B,s_A s_B}
={}&-\frac{\kappa_g^2}{4}
\int_{\mathbf k,\mathbf p_A,\mathbf p_B}
w_{A r_A}^*(\mathbf p_A+\mathbf k)w_{A s_A}(\mathbf p_A)
w_{B r_B}^*(\mathbf p_B-\mathbf k)w_{B s_B}(\mathbf p_B)\\
&\times\mathcal C\!\left[
\tau_A(p_A+\mathbf k,p_A),\tau_B(p_B-\mathbf k,p_B);\mathbf k
\right]\mathcal A_{t_f}(\omega_A+\omega_B),
\end{aligned}
\end{equation}

\noindent where $\mathcal C[\tau_A,\tau_B;\mathbf k]$ is the kernel of
Eq.~(\ref{eq:constraint-kernel}) evaluated on the one-particle stress vertices of
Eq.~(\ref{eq:one-particle-stress-vertex}). Similarly, Eqs.~(\ref{eq:tt-emission-vertex}),
(\ref{eq:graviton-jump-operator}), and (\ref{eq:tt-exchange-and-loss}) give the selected
single-graviton emission amplitudes and the mutual ordered TT exchange matrix elements:

\begin{equation}
\label{eq:emission-matrix-elements}
\langle r|L_{\alpha,\lambda\mathbf k}|s\rangle_\alpha=\frac{i\kappa_g}{2\sqrt{2k}}\int_{\mathbf
p}w^*_{\alpha r}(\mathbf p-\mathbf k)\,e^{\lambda*}_{ij}(\mathbf k)\tau^{ij}_\alpha(p-\mathbf
k,p)\,\mathcal A_{t_f}\big(\Delta_\alpha(\mathbf p,\mathbf k)\big)\,w_{\alpha s}(\mathbf p),
\end{equation}

\begin{equation}
\label{eq:tt-exchange-matrix-elements}
\begin{aligned}
\langle r_Ar_B|\mathsf V^{AB}_{\mathrm{TT}}|s_As_B\rangle
={}&\frac{\kappa_g^2}{8}\int_{\mathbf k,\mathbf p_A,\mathbf p_B}
w_{A r_A}^*(\mathbf p_A+\mathbf k)w_{A s_A}(\mathbf p_A)
w_{B r_B}^*(\mathbf p_B-\mathbf k)w_{B s_B}(\mathbf p_B)\\
&\times\tau_A^{ij}(p_A+\mathbf k,p_A)\Pi^{\mathrm{TT}}_{ij,kl}(\mathbf k)\tau_B^{kl}(p_B-\mathbf
k,p_B)\,K_{\mathrm{TT}}(\omega_A,\omega_B;k),
\end{aligned}
\end{equation}

\noindent where the mutual TT time kernel is

\begin{equation*}
\begin{aligned}
&\begin{aligned}[t]
&K_{\mathrm{TT}}(\omega_A,\omega_B;k)
=\frac{\mathcal B(\omega_A-k,\omega_B+k)+\mathcal B(\omega_B-k,\omega_A+k)}{k},
\end{aligned}\\
&\begin{aligned}[t]
&\mathcal B(a,b)=\int_0^{t_f}dt\,e^{iat}\int_0^t dt'\,e^{ibt'}=\frac{\mathcal A_{t_f}(a+b)-\mathcal
A_{t_f}(a)}{ib}.
\end{aligned}
\end{aligned}
\end{equation*}

The first term of $K_{\mathrm{TT}}$ describes emission by $B$ at $t'$ and absorption by $A$ at
$t>t'$, and the second describes the reverse process. The anti-Hermitian part of $\mathsf V^{AB}_{\mathrm{TT}}$
yields $i\mathsf K_{\mathrm{TT}}^{AB}$ and its Hermitian part yields the cross-species part of
$\tfrac12\Gamma_{\mathrm{TT}}$.

We work in the local input basis $\{|0\rangle_\alpha,|1\rangle_\alpha\}$, given by
$\{|+_x\rangle_\alpha,|-_x\rangle_\alpha\}$ in Sec.~V A and
$\{|\psi_\alpha\rangle,|\psi_\alpha^\perp\rangle\}$ in Sec.~V B.
The five quantities in Eq.~(\ref{eq:leading-entanglement-block}) thus follow from
Eqs.~(\ref{eq:constraint-matrix-elements})--(\ref{eq:tt-exchange-matrix-elements}) as

\begin{equation*}
\begin{aligned}
&\begin{aligned}[t]
&\mathcal E_C=\sum_{r_A,r_B,s_A,s_B=\pm}
\langle11|r_Ar_B\rangle\,(\mathsf K_C^{AB})_{r_Ar_B,s_As_B}\,
\langle s_As_B|00\rangle,\qquad
\mathcal E_{\mathrm{TT}}=\frac{\langle11|\mathsf
V_{\mathrm{TT}}^{AB}|00\rangle-\gamma_{\mathrm{cross}}/2}{i},
\end{aligned}\\
&\begin{aligned}[t]
&\nu_\alpha=\sum_{\lambda=1,2}\int_{\mathbf k}\big|\langle1|L_{\alpha,\lambda\mathbf
k}|0\rangle\big|^2,\qquad
\gamma_{\mathrm{cross}}=\sum_{\lambda=1,2}\int_{\mathbf k}\Big[\langle0|L_{A,\lambda\mathbf
k}|1\rangle^*\langle1|L_{B,\lambda\mathbf k}|0\rangle+(A\leftrightarrow B)\Big],
\end{aligned}
\end{aligned}
\end{equation*}

\noindent with $\langle11|\mathsf V_{\mathrm{TT}}^{AB}|00\rangle$ obtained from
Eq.~(\ref{eq:tt-exchange-matrix-elements}) by the same change of basis as for $\mathcal E_C$.

\subsection{Gaussian reduction and numerical evaluation}

The constraint and TT exchange matrix elements in Eqs.~(\ref{eq:constraint-matrix-elements})
and (\ref{eq:tt-exchange-matrix-elements}) contain the same product of four momentum-space
wavefunctions. To reduce both integrals to Gaussian averages, we first evaluate them between
the raw packets of Eq.~(\ref{eq:gaussian-branch-packets}) and then apply
Eq.~(\ref{eq:orthonormal-packets}) to the four mode indices. With $\eta_A=1$ and $\eta_B=-1$,
the raw matrix elements take the form
\begin{equation*}
\widetilde M_{r_A r_B,s_A s_B}
=\int_{\mathbf k,\mathbf p_A,\mathbf p_B}
\mathcal M(\mathbf k,\mathbf p_A,\mathbf p_B)
\prod_{\alpha=A,B}\left[f_{\alpha r_\alpha}^*(\mathbf p_\alpha+\eta_\alpha\mathbf k)
f_{\alpha s_\alpha}(\mathbf p_\alpha)\right],
\end{equation*}
where $\mathcal M$ includes the coupling, stress vertices, and time kernel.
To factorize the Gaussian weight, we introduce the midpoint momenta $\mathbf u_\alpha$
and rescale their deviations from the mean packet momenta $\bar{\mathbf p}_\alpha$,
\begin{equation*}
\mathbf u_\alpha=\mathbf p_\alpha+\frac{\eta_\alpha\mathbf k}{2}
=\bar{\mathbf p}_\alpha+\frac{\boldsymbol\xi_\alpha}{2\ell_\alpha},
\qquad
\bar{\mathbf p}_\alpha=\frac{\mathbf p_{\alpha r_\alpha}+\mathbf p_{\alpha s_\alpha}}{2},
\qquad
\Delta\mathbf p_\alpha=\mathbf p_{\alpha r_\alpha}-\mathbf p_{\alpha s_\alpha},
\end{equation*}
with $\bar{\mathbf a}_\alpha$ and $\Delta\mathbf a_\alpha$ defined analogously.
Completing the square in each pair of wavefunctions gives
\begin{equation*}
\frac{d^3p_\alpha}{(2\pi)^3}
f_{\alpha r_\alpha}^*(\mathbf p_\alpha+\eta_\alpha\mathbf k)f_{\alpha s_\alpha}(\mathbf p_\alpha)
=\frac{d^3\xi_\alpha}{(2\pi)^{3/2}}e^{-\boldsymbol\xi_\alpha^2/2}
e^{-\ell_\alpha^2|\eta_\alpha\mathbf k-\Delta\mathbf p_\alpha|^2/2
+i\mathbf u_\alpha\cdot\Delta\mathbf a_\alpha+i\eta_\alpha\mathbf k\cdot\bar{\mathbf a}_\alpha}.
\end{equation*}
At fixed $\mathbf k$, the two midpoint integrals thus reduce to a Gaussian average over independent
standard normal three-vectors $\boldsymbol\xi_A$ and $\boldsymbol\xi_B$,
\begin{equation*}
\mathbb E_{AB}[F]\equiv\int d\gamma(\boldsymbol\xi_A)\,d\gamma(\boldsymbol\xi_B)\,F,
\qquad d\gamma(\boldsymbol\xi)=\frac{e^{-\boldsymbol\xi^2/2}}{(2\pi)^{3/2}}\,d^3\xi.
\end{equation*}
Suppressing the mode indices, we obtain
\begin{equation*}
\begin{aligned}
\widetilde M&=\int_{\mathbf k}e^{-D(\mathbf k)}\,
\mathbb E_{AB}\!\left[e^{i\varphi}\mathcal M(\mathbf k,\mathbf p_A,\mathbf p_B)\right],\\
D(\mathbf k)&=\tfrac12\sum_\alpha\ell_\alpha^2|\eta_\alpha\mathbf k-\Delta\mathbf p_\alpha|^2,
\qquad
\varphi=\sum_\alpha\mathbf u_\alpha\cdot\Delta\mathbf a_\alpha+
\mathbf k\cdot(\bar{\mathbf a}_A-\bar{\mathbf a}_B).
\end{aligned}
\end{equation*}
Up to this point, the reduction is common to both the constraint and TT exchange matrix elements.
Their numerical evaluation differs in the treatment of the remaining momentum-transfer integral. For
mutual TT exchange, we directly complete the square in \(\mathbf k\), giving $D(\mathbf k)=D(\mathbf
k_0)+Q|\mathbf k-\mathbf k_0|^2/2$, where $Q=\ell_A^2+\ell_B^2$ and $\mathbf
k_0=(\ell_A^2\Delta\mathbf p_A-\ell_B^2\Delta\mathbf p_B)/Q$. Introducing a third independent
standard normal vector $\boldsymbol\xi_0$ and denoting the joint Gaussian average by $\mathbb
E_{0AB}$, we obtain
\begin{equation*}
\widetilde M=
\frac{\exp[-\ell_A^2\ell_B^2|\Delta\mathbf p_A+\Delta\mathbf p_B|^2/(2Q)]}{(2\pi Q)^{3/2}}\,
\mathbb E_{0AB}\!\left[e^{i\varphi}\mathcal M(\mathbf k,\mathbf p_A,\mathbf p_B)\right],
\qquad
\mathbf k=\mathbf k_0+\frac{\boldsymbol\xi_0}{\sqrt Q},
\quad \mathbf p_\alpha=\mathbf u_\alpha-\frac{\eta_\alpha\mathbf k}{2}.
\end{equation*}
We evaluate this average by scrambled Sobol quasi-Monte Carlo
integration and use the same method for products of the selected emission amplitudes
in Eq.~(\ref{eq:emission-matrix-elements}).

For the constraint matrix element $\widetilde K_C^{AB}$, direct Gaussian averaging is
complicated by the singular behavior of the constraint kernel near $k=0$ and the rapid
oscillations of the packet and recoil phases. To facilitate numerical evaluation, we retain
the $\mathbf k$ integral explicitly and absorb the inverse powers of $k$ and the leading
oscillatory phases into the Gaussian weight. Recombining the transverse and longitudinal currents in
Eq.~(\ref{eq:constraint-kernel}), we write the kernel in Laplace form,
\begin{equation*}
\begin{aligned}
\mathcal C[\tau_A,\tau_B;\mathbf k]&=\frac{X}{k^2}+\frac{Y}{k^4}
=\int_0^\infty d\beta\,(X+\beta Y)e^{-\beta k^2},\\
X&=\tfrac12\varepsilon_A\varepsilon_B-2\mathbf j_A\cdot\mathbf j_B
+\tfrac12(\varepsilon_A S_B+S_A\varepsilon_B),\qquad
Y=\tfrac12(\mathbf j_A\cdot\mathbf k)(\mathbf j_B\cdot\mathbf k).
\end{aligned}
\end{equation*}
Restoring the time integral in $\mathcal A_{t_f}$ to combine the recoil and packet phases,
we obtain from Eq.~(\ref{eq:constraint-matrix-elements})
\begin{equation*}
\begin{aligned}
\widetilde K_C^{AB}
&=-\frac{\kappa_g^2}{4}\int_{\mathbf k}e^{-D(\mathbf k)}
\mathbb E_{AB}\!\left[e^{i\varphi}\mathcal C[\tau_A,\tau_B;\mathbf k]\,
\mathcal A_{t_f}(\omega_A+\omega_B)\right]\\
&=-\frac{\kappa_g^2}{4}\int_0^{t_f}dt\int_0^\infty d\beta\int_{\mathbf k}
e^{-D(\mathbf k)-\beta k^2}
\mathbb E_{AB}\!\left[(X+\beta Y)e^{i\varphi+it(\omega_A+\omega_B)}\right].
\end{aligned}
\end{equation*}

To absorb the terms linear in the midpoint momenta, we split off the nonrelativistic
recoil energy in Eq.~(\ref{eq:recoil-energies}) and retain the exact residual $\delta\omega_\alpha$.
This gives
\begin{equation*}
\omega_\alpha=\frac{\eta_\alpha\mathbf u_\alpha\cdot\mathbf k}{m_\alpha}
+\delta\omega_\alpha,\qquad
\varphi+t(\omega_A+\omega_B)
=\mathbf k\cdot(\bar{\mathbf a}_A-\bar{\mathbf a}_B)
+\sum_\alpha\big(\mathbf u_\alpha\cdot\mathbf b_\alpha+t\delta\omega_\alpha\big),
\quad
\mathbf b_\alpha=\Delta\mathbf a_\alpha+\frac{\eta_\alpha t\mathbf k}{m_\alpha}.
\end{equation*}
At fixed $t$ and $\mathbf k$, the linear phase shifts the center of each midpoint Gaussian,
\begin{equation*}
-\frac{\boldsymbol\xi_\alpha^2}{2}+i\mathbf u_\alpha\cdot\mathbf b_\alpha
=-\frac12\left(\boldsymbol\xi_\alpha-\frac{i\mathbf b_\alpha}{2\ell_\alpha}\right)^2
+i\bar{\mathbf p}_\alpha\cdot\mathbf b_\alpha-\frac{\mathbf b_\alpha^2}{8\ell_\alpha^2}.
\end{equation*}
Collecting the remaining terms in the exponent of $\widetilde K_C^{AB}$ by powers
of $\mathbf k$ gives
\begin{equation*}
\begin{aligned}
&-D(\mathbf k)-\beta k^2+i\mathbf k\cdot(\bar{\mathbf a}_A-\bar{\mathbf a}_B)
+\sum_\alpha\left(i\bar{\mathbf p}_\alpha\cdot\mathbf b_\alpha
-\frac{\mathbf b_\alpha^2}{8\ell_\alpha^2}\right)
=F_0+\mathbf B(t)\cdot\mathbf k-[q(t)+\beta]k^2,\\
&F_0=\sum_\alpha\left[-\frac{\ell_\alpha^2}{2}|\Delta\mathbf p_\alpha|^2
-\frac{|\Delta\mathbf a_\alpha|^2}{8\ell_\alpha^2}
+i\bar{\mathbf p}_\alpha\cdot\Delta\mathbf a_\alpha\right],\qquad
q(t)=\frac Q2+\sum_\alpha\frac{t^2}{8m_\alpha^2\ell_\alpha^2},\\
&\mathbf B(t)=\sum_\alpha\eta_\alpha\left[
\ell_\alpha^2\Delta\mathbf p_\alpha-\frac{t\Delta\mathbf a_\alpha}{4m_\alpha\ell_\alpha^2}
+i\left(\bar{\mathbf a}_\alpha+\frac{t\bar{\mathbf p}_\alpha}{m_\alpha}\right)\right].
\end{aligned}
\end{equation*}
For the equal masses and widths of Sec.~V, $q(t)=\ell^2+t^2/(4m^2\ell^2)$.
Completing the square in $\mathbf k$ gives the center $\mathbf B(t)/[2(q(t)+\beta)]$
and the normalization
\begin{equation*}
\int_{\mathbf k}e^{\mathbf B(t)\cdot\mathbf k-[q(t)+\beta]k^2}
=\frac{e^{\mathbf B(t)^2/[4(q(t)+\beta)]}}{[4\pi(q(t)+\beta)]^{3/2}}.
\end{equation*}
To absorb the denominator into the measure and map the $\beta$ integral to a finite interval,
we set
\begin{equation*}
z=\frac{1}{2\sqrt{q(t)+\beta}},\qquad
\frac{d\beta}{[q(t)+\beta]^{3/2}}=-4\,dz,\qquad
\beta=\frac{1}{4z^2}-q(t).
\end{equation*}
With $\kappa_g^2=32\pi G$, the shifted Gaussian integral used to evaluate the constraint
matrix element is
\begin{equation*}
\widetilde K_C^{AB}=
-\frac{4G}{\sqrt{\pi}}\int_0^{t_f}dt\int_0^{1/(2\sqrt{q(t)})}dz\,
e^{F_0+z^2\mathbf B(t)^2}
\mathbb E_{0AB}\!\left[(X+\beta Y)e^{it(\delta\omega_A+\delta\omega_B)}\right],
\end{equation*}
where the stress vertices and recoil energies are evaluated at the shifted momenta
\begin{equation*}
\mathbf k=2z^2\mathbf B(t)+\sqrt{2}\,z\boldsymbol\xi_0,\qquad
\mathbf u_\alpha=\bar{\mathbf p}_\alpha+\frac{i\mathbf b_\alpha}{4\ell_\alpha^2}
+\frac{\boldsymbol\xi_\alpha}{2\ell_\alpha},\qquad
\mathbf p_\alpha=\mathbf u_\alpha-\frac{\eta_\alpha\mathbf k}{2},
\end{equation*}
with the positive-real-part branch of the relativistic energies. We evaluate the Gaussian average by Gauss--Hermite quadrature
and the integrals over $t$ and $z$ by Gauss--Legendre quadrature.

Finally, to calculate the selection probability $p_{\mathrm{sel}}$ in
Eq.~(\ref{eq:selection-probability}), we need the probability that graviton emission takes either
particle outside its selected modes.
In addition to the selected emission amplitudes of Eq.~(\ref{eq:emission-matrix-elements}),
we therefore need the same-species contributions to the loss operator
$\Gamma_{\mathrm{TT}}$ in Eq.~(\ref{eq:tt-exchange-and-loss}),
\begin{equation*}
\Gamma_{\mathrm{TT}}^{\alpha\alpha}
=\sum_{\lambda=1,2}\int_{\mathbf k}
L_{\alpha,\lambda\mathbf k}^{\dagger}L_{\alpha,\lambda\mathbf k},
\qquad \alpha=A,B.
\end{equation*}
The two vertices transfer equal and opposite momenta to the same particle.
Both external wavefunctions thus depend on the same momentum $\mathbf p$, leaving the
intermediate momentum $\mathbf p-\mathbf k$ unrestricted.
To isolate the radial oscillations, we use the emission energy mismatch
$u=E_{\mathbf p-\mathbf k}+k-E$ as the integration variable, with $E=E_{\mathbf p}$.
At fixed $p=|\mathbf p|$ and $\mu=\widehat{\mathbf p}\cdot\widehat{\mathbf k}$, we obtain
\begin{equation*}
k=\frac{u(2E+u)}{2(E-p\mu+u)},\qquad
\frac{k\,dk}{E_{\mathbf p-\mathbf k}}=\frac{u(2E+u)}{2(E-p\mu+u)^2}\,du .
\end{equation*}
The radial integral in the loss term thus becomes
\begin{equation*}
\int_0^\infty\frac{k\,dk}{E_{\mathbf p-\mathbf k}}|\mathcal A_{t_f}(u)|^2
=\int_0^\infty du\,\frac{(2E+u)[1-\cos(ut_f)]}{u(E-p\mu+u)^2}.
\end{equation*}
This integral reduces to sine and cosine integrals without an ultraviolet cutoff.
By Eq.~(\ref{eq:emission-recoil-split}), subtracting the probability of emission within
the selected modes from the total emission probability for each particle and summing over
$A$ and $B$ gives $1-p_{\mathrm{sel}}$ to order $G$.


\clearpage\begin{thebibliography}{99}

\bibitem[1]{ref1} S. Bose, A. Mazumdar, G. W. Morley, H. Ulbricht, M. Toro\v{s}, M. Paternostro, A.
  Geraci, P. Barker, M. S. Kim, and G. Milburn, ``Spin entanglement witness for quantum gravity,''
  Phys. Rev. Lett. \textbf{119}, 240401 (2017),
  \href{https://doi.org/10.1103/PhysRevLett.119.240401}{doi:10.1103/PhysRevLett.119.240401}.
\bibitem[2]{ref2} C. Marletto and V. Vedral, ``Gravitationally induced entanglement between two
  massive particles is sufficient evidence of quantum effects in gravity,'' Phys. Rev. Lett.
  \textbf{119}, 240402 (2017),
  \href{https://doi.org/10.1103/PhysRevLett.119.240402}{doi:10.1103/PhysRevLett.119.240402}.
\bibitem[3]{ref3} S. Bose, I. Fuentes, A. A. Geraci, S. M. Khan, S. Qvarfort, M. Rademacher, M.
  Rashid, M. Toro\v{s}, H. Ulbricht, and C. C. Wanjura, ``Massive quantum systems as interfaces of
  quantum mechanics and gravity,'' Rev. Mod. Phys. \textbf{97}, 015003 (2025),
  \href{https://doi.org/10.1103/RevModPhys.97.015003}{doi:10.1103/RevModPhys.97.015003},
  \href{https://arxiv.org/abs/2311.09218}{arXiv:2311.09218}.
\bibitem[4]{ref4} C. Marletto and V. Vedral, ``Quantum-information methods for quantum gravity
  laboratory-based tests,'' Rev. Mod. Phys. \textbf{97}, 015006 (2025),
  \href{https://doi.org/10.1103/RevModPhys.97.015006}{doi:10.1103/RevModPhys.97.015006},
  \href{https://arxiv.org/abs/2410.07262}{arXiv:2410.07262}.
\bibitem[5]{ref5} C. Anastopoulos, M. Lagouvardos, and K. Savvidou, ``Gravitational effects in
  macroscopic quantum systems: a first-principles analysis,'' Class. Quantum Grav. \textbf{38},
  155012 (2021), \href{https://doi.org/10.1088/1361-6382/ac0bf9}{doi:10.1088/1361-6382/ac0bf9},
  \href{https://arxiv.org/abs/2103.08044}{arXiv:2103.08044}.
\bibitem[6]{ref6} E. Mart\'{i}n-Mart\'{i}nez and T. R. Perche, ``What gravity mediated entanglement
  can really tell us about quantum gravity,'' Phys. Rev. D \textbf{108}, L101702 (2023),
  \href{https://doi.org/10.1103/PhysRevD.108.L101702}{doi:10.1103/PhysRevD.108.L101702},
  \href{https://arxiv.org/abs/2208.09489}{arXiv:2208.09489}.
\bibitem[7]{ref7} A. Belenchia, R. M. Wald, F. Giacomini, E. Castro-Ruiz, \v{C}. Brukner, and M.
  Aspelmeyer, ``Quantum superposition of massive objects and the quantization of gravity,'' Phys. Rev.
  D \textbf{98}, 126009 (2018),
  \href{https://doi.org/10.1103/PhysRevD.98.126009}{doi:10.1103/PhysRevD.98.126009},
  \href{https://arxiv.org/abs/1807.07015}{arXiv:1807.07015}.
\bibitem[8]{ref8} D. L. Danielson, G. Satishchandran, and R. M. Wald, ``Gravitationally mediated
  entanglement: Newtonian field versus gravitons,'' Phys. Rev. D \textbf{105}, 086001 (2022),
  \href{https://doi.org/10.1103/PhysRevD.105.086001}{doi:10.1103/PhysRevD.105.086001},
  \href{https://arxiv.org/abs/2112.10798}{arXiv:2112.10798}.
\bibitem[9]{mitrakos} N. Mitrakos, M. Papageorgiou, T. R. Perche, and M. Christodoulou,
  ``When does entanglement through gravity imply gravitons?'' Phys. Rev. D \textbf{114}, 025019 (2026),
  \href{https://doi.org/10.1103/lq47-1hfg}{doi:10.1103/lq47-1hfg},
  \href{https://arxiv.org/abs/2601.03214}{arXiv:2601.03214}.
\bibitem[10]{ref9} M. Christodoulou, A. Di Biagio, M. Aspelmeyer, \v{C}. Brukner, C. Rovelli, and R.
  Howl, ``Locally mediated entanglement in linearized quantum gravity,'' Phys. Rev. Lett.
  \textbf{130}, 100202 (2023),
  \href{https://doi.org/10.1103/PhysRevLett.130.100202}{doi:10.1103/PhysRevLett.130.100202},
  \href{https://arxiv.org/abs/2202.03368}{arXiv:2202.03368}.
\bibitem[11]{ref10} J. F. Donoghue, ``General relativity as an effective field theory: The leading
  quantum corrections,'' Phys. Rev. D \textbf{50}, 3874--3888 (1994),
  \href{https://doi.org/10.1103/PhysRevD.50.3874}{doi:10.1103/PhysRevD.50.3874},
  \href{https://arxiv.org/abs/gr-qc/9405057}{arXiv:gr-qc/9405057}.
\bibitem[12]{ref12} J. Yant and M. Blencowe, ``Operational quantum field theoretic model for
  gravitationally induced entanglement,'' Phys. Rev. D \textbf{114}, 026006 (2026),
  \href{https://doi.org/10.1103/rvky-5ppb}{doi:10.1103/rvky-5ppb},
  \href{https://arxiv.org/abs/2503.20855}{arXiv:2503.20855}.
\bibitem[13]{trenggana} A. Trenggana and F. P. Zen, ``Coherent entanglement between massive
  oscillators from the quantized gravitational field,'' Gen. Relativ. Gravit. \textbf{58}, 135 (2026),
  \href{https://doi.org/10.1007/s10714-026-03637-9}{doi:10.1007/s10714-026-03637-9},
  \href{https://arxiv.org/abs/2606.12901}{arXiv:2606.12901}.
\bibitem[14]{ref20} R. Arnowitt, S. Deser, and C. W. Misner, ``The dynamics of general relativity,''
  in \emph{Gravitation: An Introduction to Current Research}, edited by L. Witten (Wiley, New York,
  1962), Chap. 7, p. 227; republished in Gen. Relativ. Gravit. \textbf{40}, 1997--2027 (2008),
  \href{https://doi.org/10.1007/s10714-008-0661-1}{doi:10.1007/s10714-008-0661-1},
  \href{https://arxiv.org/abs/gr-qc/0405109}{arXiv:gr-qc/0405109}.
\bibitem[15]{ref21} P. A. M. Dirac, ``The theory of gravitation in Hamiltonian form,'' Proc. R. Soc.
  Lond. A \textbf{246}, 333--343 (1958),
  \href{https://doi.org/10.1098/rspa.1958.0142}{doi:10.1098/rspa.1958.0142}.
\bibitem[16]{ref22} P. A. M. Dirac, \emph{Lectures on Quantum Mechanics} (Belfer Graduate School of
  Science, Yeshiva University, New York, 1964).
\bibitem[17]{ref13} T. Regge and C. Teitelboim, ``Role of surface integrals in the Hamiltonian
  formulation of general relativity,'' Ann. Phys. (N.Y.) \textbf{88}, 286--318 (1974),
  \href{https://doi.org/10.1016/0003-4916(74)90404-7}{doi:10.1016/0003-4916(74)90404-7}.
\bibitem[18]{ref14} R. Benguria, P. Cordero, and C. Teitelboim, ``Aspects of the Hamiltonian dynamics
  of interacting gravitational gauge and Higgs fields with applications to spherical symmetry,''
  Nucl. Phys. B \textbf{122}, 61--99 (1977),
  \href{https://doi.org/10.1016/0550-3213(77)90426-6}{doi:10.1016/0550-3213(77)90426-6}.
\bibitem[19]{ref15} J. Lee and R. M. Wald, ``Local symmetries and constraints,'' J. Math. Phys.
  \textbf{31}, 725--743 (1990), \href{https://doi.org/10.1063/1.528801}{doi:10.1063/1.528801}.
\bibitem[20]{ref16} D. Harlow and J.-Q. Wu, ``Covariant phase space with boundaries,'' J. High Energy
  Phys. \textbf{10} (2020) 146,
  \href{https://doi.org/10.1007/JHEP10(2020)146}{doi:10.1007/JHEP10(2020)146},
  \href{https://arxiv.org/abs/1906.08616}{arXiv:1906.08616}.
\bibitem[21]{ref17} P. A. M. Dirac, ``Gauge invariant formulation of quantum electrodynamics,'' Can.
  J. Phys. \textbf{33}, 650 (1955), \href{https://doi.org/10.1139/p55-081}{doi:10.1139/p55-081}.
\bibitem[22]{ref18} W. Donnelly and S. B. Giddings, ``Diffeomorphism-invariant observables and their
  nonlocal algebra,'' Phys. Rev. D \textbf{93}, 024030 (2016); Erratum: Phys. Rev. D \textbf{94},
  029903 (2016), \href{https://doi.org/10.1103/PhysRevD.93.024030}{doi:10.1103/PhysRevD.93.024030},
  \href{https://arxiv.org/abs/1507.07921}{arXiv:1507.07921}.
\bibitem[23]{ref19} S. B. Giddings and J. Perkins, ``Perturbative quantum evolution of the
  gravitational state and dressing in general backgrounds,'' Phys. Rev. D \textbf{110}, 026012
  (2024), \href{https://doi.org/10.1103/PhysRevD.110.026012}{doi:10.1103/PhysRevD.110.026012},
  \href{https://arxiv.org/abs/2209.06836}{arXiv:2209.06836}.
\bibitem[24]{ref23} P.-O. L\"{o}wdin, ``On the non-orthogonality problem connected with the use of
  atomic wave functions in the theory of molecules and crystals,'' J. Chem. Phys. \textbf{18},
  365--375 (1950), \href{https://doi.org/10.1063/1.1747632}{doi:10.1063/1.1747632}.
\bibitem[25]{ref24} G. Vidal and R. F. Werner, ``Computable measure of entanglement,'' Phys. Rev. A
  \textbf{65}, 032314 (2002),
  \href{https://doi.org/10.1103/PhysRevA.65.032314}{doi:10.1103/PhysRevA.65.032314}.
\bibitem[26]{ref25} A. Peres, ``Separability criterion for density matrices,'' Phys. Rev. Lett.
  \textbf{77}, 1413--1415 (1996),
  \href{https://doi.org/10.1103/PhysRevLett.77.1413}{doi:10.1103/PhysRevLett.77.1413}.
\bibitem[27]{ref26} M. Horodecki, P. Horodecki, and R. Horodecki, ``Separability of mixed states:
  necessary and sufficient conditions,'' Phys. Lett. A \textbf{223}, 1 (1996),
  \href{https://doi.org/10.1016/S0375-9601(96)00706-2}{doi:10.1016/S0375-9601(96)00706-2}.
\bibitem[28]{ref27} \'{E}. Gourgoulhon, \emph{3+1 Formalism in General Relativity: Bases of
  Numerical Relativity}, Lecture Notes in Physics Vol. 846 (Springer, Berlin, Heidelberg, 2012),
  \href{https://doi.org/10.1007/978-3-642-24525-1}{doi:10.1007/978-3-642-24525-1}; lecture-note
  version: ``3+1 formalism and bases of numerical relativity,''
  \href{https://arxiv.org/abs/gr-qc/0703035}{arXiv:gr-qc/0703035} (2007).
\bibitem[29]{ref28} T. W. Baumgarte and S. L. Shapiro, \emph{Numerical Relativity: Solving
  Einstein's Equations on the Computer} (Cambridge University Press, Cambridge, 2010).
\bibitem[30]{ref29} C. W. Misner, K. S. Thorne, and J. A. Wheeler, \emph{Gravitation} (W. H.
  Freeman, San Francisco, 1973), Chap. 21.
\bibitem[31]{ref30} R. M. Wald, \emph{General Relativity} (University of Chicago Press, Chicago,
  1984), Appendix E.
\bibitem[32]{ref31} E. Poisson, \emph{A Relativist's Toolkit: The Mathematics of Black-Hole
  Mechanics} (Cambridge University Press, Cambridge, 2004), Chaps. 3 and 4.
\bibitem[33]{ref32} J. W. York, Jr., ``Kinematics and dynamics of general relativity,'' in
  \emph{Sources of Gravitational Radiation}, edited by L. L. Smarr (Cambridge University Press,
  Cambridge, 1979), pp. 83--126.
\bibitem[34]{ref33} J. M. Pons, D. C. Salisbury, and L. C. Shepley, ``Gauge transformations in the
  Lagrangian and Hamiltonian formalisms of generally covariant theories,'' Phys. Rev. D \textbf{55},
  658--668 (1997), \href{https://doi.org/10.1103/PhysRevD.55.658}{doi:10.1103/PhysRevD.55.658},
  \href{https://arxiv.org/abs/gr-qc/9612037}{arXiv:gr-qc/9612037}.
\bibitem[35]{ref34} L. Castellani, ``Symmetries in constrained Hamiltonian systems,'' Ann. Phys.
  (N.Y.) \textbf{143}, 357--371 (1982),
  \href{https://doi.org/10.1016/0003-4916(82)90031-8}{doi:10.1016/0003-4916(82)90031-8}.
\bibitem[36]{ref35} L. Smarr and J. W. York, Jr., ``Kinematical conditions in the construction of
  spacetime,'' Phys. Rev. D \textbf{17}, 2529--2551 (1978),
  \href{https://doi.org/10.1103/PhysRevD.17.2529}{doi:10.1103/PhysRevD.17.2529}.
\bibitem[37]{ref36} J. W. York, Jr., ``Conformally invariant orthogonal decomposition of symmetric
  tensors on Riemannian manifolds and the initial-value problem of general relativity,'' J. Math.
  Phys. \textbf{14}, 456--464 (1973),
  \href{https://doi.org/10.1063/1.1666338}{doi:10.1063/1.1666338}.
\bibitem[38]{ref38} M. Henneaux and C. Teitelboim, \emph{Quantization of Gauge Systems} (Princeton
  University Press, Princeton, 1992).
\bibitem[39]{ledvinka} T. Ledvinka, G. Sch\"{a}fer, and J. Bi\v{c}\'{a}k, ``Relativistic
  closed-form Hamiltonian for many-body gravitating systems in the post-Minkowskian approximation,''
  Phys. Rev. Lett. \textbf{100}, 251101 (2008),
  \href{https://doi.org/10.1103/PhysRevLett.100.251101}{doi:10.1103/PhysRevLett.100.251101},
  \href{https://arxiv.org/abs/0807.0214}{arXiv:0807.0214}.
\bibitem[40]{ref39} M. Henneaux and C. Troessaert, ``BMS group at spatial infinity: the Hamiltonian
  (ADM) approach,'' J. High Energy Phys. \textbf{03} (2018) 147,
  \href{https://doi.org/10.1007/JHEP03(2018)147}{doi:10.1007/JHEP03(2018)147},
  \href{https://arxiv.org/abs/1801.03718}{arXiv:1801.03718}.
\bibitem[41]{ref37} \'{E}. \'{E}. Flanagan and S. A. Hughes, ``The basics of gravitational wave
  theory,'' New J. Phys. \textbf{7}, 204 (2005),
  \href{https://doi.org/10.1088/1367-2630/7/1/204}{doi:10.1088/1367-2630/7/1/204},
  \href{https://arxiv.org/abs/gr-qc/0501041}{arXiv:gr-qc/0501041}.
\bibitem[42]{ref40} H. Bondi, M. G. J. van der Burg, and A. W. K. Metzner, ``Gravitational waves in
  general relativity. VII. Waves from axi-symmetric isolated systems,'' Proc. R. Soc. Lond. A
  \textbf{269}, 21--52 (1962),
  \href{https://doi.org/10.1098/rspa.1962.0161}{doi:10.1098/rspa.1962.0161}.
\bibitem[43]{ref41} R. Sachs, ``Asymptotic symmetries in gravitational theory,'' Phys. Rev.
  \textbf{128}, 2851--2864 (1962),
  \href{https://doi.org/10.1103/PhysRev.128.2851}{doi:10.1103/PhysRev.128.2851}.
\bibitem[44]{ref42} A. Ashtekar, ``Geometry and physics of null infinity,'' in \emph{Surveys in
  Differential Geometry XX: One Hundred Years of General Relativity}, edited by L. Bieri and S.-T.
  Yau (International Press, Boston, 2015), pp. 99--122,
  \href{https://arxiv.org/abs/1409.1800}{arXiv:1409.1800}.
\bibitem[45]{ref43} A. Strominger and A. Zhiboedov, ``Gravitational memory, BMS supertranslations and
  soft theorems,'' J. High Energy Phys. \textbf{01} (2016) 086,
  \href{https://doi.org/10.1007/JHEP01(2016)086}{doi:10.1007/JHEP01(2016)086},
  \href{https://arxiv.org/abs/1411.5745}{arXiv:1411.5745}.
\bibitem[46]{ref44} B. Dittrich, ``Partial and complete observables for Hamiltonian constrained
  systems,'' Gen. Relativ. Gravit. \textbf{39}, 1891--1927 (2007),
  \href{https://doi.org/10.1007/s10714-007-0495-2}{doi:10.1007/s10714-007-0495-2},
  \href{https://arxiv.org/abs/gr-qc/0411013}{arXiv:gr-qc/0411013}.
\bibitem[47]{toros} M. Toro\v{s}, M. Schut, P. Andriolo, S. Bose, and A. Mazumdar, ``Relativistic
  dips in entangling power of gravity,'' Phys. Rev. D \textbf{111}, 036026 (2025),
  \href{https://doi.org/10.1103/PhysRevD.111.036026}{doi:10.1103/PhysRevD.111.036026},
  \href{https://arxiv.org/abs/2405.04661}{arXiv:2405.04661}.
\bibitem[48]{ref52} L. D. Landau and E. M. Lifshitz, \emph{Mechanics}, 3rd ed., Course of
  Theoretical Physics Vol. 1 (Pergamon, Oxford, 1976), Sec. 40.

\end{thebibliography}
\end{document}